\documentclass[aps,twocolumn,prd,reprint,preprintnumbers,superscriptaddress,nofootinbib,floatfix]{revtex4-2}

\usepackage{microtype}
\usepackage{amsmath,amstext, amssymb, amsthm, amsfonts, slashed}
\usepackage{physics}
\usepackage{mathtools}
\usepackage{graphicx}
\usepackage{tikz}
\usepackage{booktabs}
\usepackage{array}
\usepackage{dcolumn}
\usepackage{bm}
\usepackage{multirow}
\usepackage{dsfont}
\usepackage[normalem]{ulem}
\usepackage{footmisc}
\usepackage[colorlinks=true,urlcolor=blue,linkcolor=blue,citecolor=blue,hypertexnames]{hyperref}
\usepackage[nameinlink]{cleveref}
\Crefname{appsec}{Appendix}{Appendices}
\usepackage{float}
\usepackage{placeins}
\hypersetup{colorlinks=true, linkcolor=blue, citecolor=blue, urlcolor=blue, linktoc=all, linktocpage=true}
\makeatletter
\def\switch@array{\let\@array@sw\@array@sw@LaTeX}
\makeatother

\graphicspath{{./figures/}{./}}

\usepackage{xcolor}
\begin{document}

\title{From renormalization group flows to inflation in quadratic gravity}

\author{Carlos Pastor-Marcos}
\affiliation{Institut f\"ur Theoretische Physik, Universit\"at Heidelberg, Philosophenweg 16, 69120 Heidelberg, Germany}

\author{Niayesh Afshordi}
\affiliation{Department of Physics and Astronomy, University of Waterloo, 200 University Ave W, N2L 3G1, Waterloo, Canada}
\affiliation{Waterloo Centre for Astrophysics, University of Waterloo, Waterloo, ON, N2L 3G1, Canada}
\affiliation{Perimeter Institute for Theoretical Physics, 31 Caroline St N, Waterloo, Canada}

%
\begin{abstract}
In quadratic gravity, the couplings run with the renormalization group (RG) scale, and, once this scale is identified with the curvature, each RG trajectory becomes a model of inflation. In this work, we derive, for any trajectory on the tachyon-free branch, an exact map that expresses the first-order slow-roll observables through a single function, the logarithmic slope of the running $R^2$ coupling, which encodes the other couplings, and that gives the universality classes of inflation and the $\alpha$-attractors a physical meaning in terms of the RG flow. This map offers a powerful framework to unify the Starobinsky model with the trajectories near an interacting fixed point and those with an asymptotically free Weyl coupling, recovering their published predictions. In addition, it yields one universal condition for inflation to end, which, on this branch at one loop, the standard running meets, whereas the momentum-induced one, in the minimal gauge and for a running driven by the Weyl coupling, does not. We then confront the fixed-point and one-loop trajectories with current data and find that the scalar spectral index does not yet decide between them, whereas the tensor-to-scalar ratio can. In particular, we show that measuring the latter with an uncertainty of order $10^{-3}$, as forecasted, e.g., for LiteBIRD, could distinguish broad categories of RG flows. Our map thus makes the cosmic microwave background a probe of the ultraviolet behavior of quadratic gravity, and translates any new result on the running of the $R^2$ coupling into inflationary predictions.
\end{abstract}

\maketitle

\section{Introduction}
\label{sec:intro}

Starobinsky inflation \cite{Starobinsky:1980te} is one of the simplest models of inflation and a reference model for the measurements of the cosmic microwave background (CMB) \cite{Planck:2018jri,BICEP:2021xfz,AtacamaCosmologyTelescope:2025blo,AtacamaCosmologyTelescope:2025nti,Balkenhol:2025wms}. Its central ingredient, a term quadratic in the Ricci scalar, is also the one that makes gravity renormalizable once the square of the Weyl tensor is added \cite{Stelle:1976gc}. In such a theory, the coefficient of $R^2$ is a coupling like any other, and quantum corrections make it run with the renormalization group (RG) scale. How it does so in the ultraviolet (UV) is not yet settled, since two different behaviors have been found. In perturbation theory, the Weyl coupling is asymptotically free (AF) \cite{Fradkin:1981iu,Avramidi:1985ki,deBerredo-Peixoto:2004cjk}, i.e., it vanishes logarithmically in the UV. This is the setting of the one-loop flows of \cite{Buccio:2024hys,Liu:2025nwz,Liu:2026plm}, where the running of the two quadratic couplings was computed with different prescriptions. Functional RG (FRG) computations find in addition, within their respective truncations, an interacting fixed point (FP), i.e., a point at which the couplings stop running at finite nonzero values, and at which gravity would be asymptotically safe (AS) \cite{Weinberg:1980gg,Reuter:1996cp,Lauscher:2002sq,Codello:2006in,Codello:2007bd,Machado:2007ea,Codello:2008vh,Benedetti:2009rx,Falls:2014tra,Falls:2020qhj} (see \cite{Percacci:2017fkn,Reuter:2019byg,Bonanno:2020bil} for reviews), and both behaviors can actually be present in the same flow \cite{Sen:2021ffc}. The AF and AS scenarios are alternative UV completions of the same action, and which one is realized in nature is still an open question.

The running is also what connects these questions with inflation. Pure $R^2$ gravity is scale invariant and on its own gives an exactly flat potential in which inflation never ends, so it is the scale dependence of the $R^2$ coupling that tilts the potential and can bring inflation to an end. Since inflation takes place at energies far above those of any laboratory experiment, the CMB is in turn one of the few places where the running found in perturbative and FRG computations can be confronted with data, and where the AF and AS behaviors of the same coupling could leave different imprints. Evaluating the running coupling at a scale set by the curvature, a procedure known as RG improvement, turns each RG trajectory into an inflationary model. This procedure is an approximation to the full quantum effective action, and the scale can be identified in more than one way \cite{Platania:2020lqb,Bonanno:2020bil}. Nevertheless, it retains the effect that matters for inflation, i.e., the tilt of the potential, and this is why the cosmological works discussed below rely on it. The natural question is then which RG trajectories give an acceptable model of inflation.

This question has been addressed so far along two lines. Cosmologies built from the RG flow near an interacting FP, as in AS, have been studied for a long time \cite{Bonanno:2001xi,Weinberg:2009wa,Hindmarsh:2011hx,Bonanno:2017pkg,Gubitosi:2018gsl,Platania:2020lqb,Chojnacki:2021fag}. For quadratic gravity, it was shown in \cite{Copeland:2013vva,Bonanno:2015fga} that a relevant direction of the $R^2$ coupling gives a Starobinsky-like plateau, and in \cite{Bonanno:2018gck,Platania:2019qvo} that the data constrain the critical exponents and the matter content of the underlying FP. On the AF side, a UV completion of the Big Bang was obtained in \cite{Liu:2025nwz} from the one-loop running of quadratic gravity, and the standard one-loop running on the tachyon-free branch, including that of the Gauss-Bonnet term, was studied in \cite{Liu:2026plm}. In particular, it was shown there that the spectral index of these trajectories does not depend on the prescription used for the running, and a lower bound on the tensor-to-scalar ratio was derived, with the amplitude of the scalar spectrum fixing the matter content of the theory. A closely related logarithmic deformation of $R^2$ had been studied earlier in \cite{Liu:2018hno}.

\looseness=-1
Beta functions have also been used before to set the slow-roll parameters. In agravity \cite{Salvio:2014soa,Salvio:2017qkx}, a theory of gravity and matter with only dimensionless couplings, the slow-roll parameters are given by the beta functions of the theory, and the same reading is used in \cite{Liu:2026plm} to turn the one-loop flow into a potential. From a different direction, and motivated by holography \cite{McFadden:2009fg}, models of inflation were sorted in \cite{Kiritsis:2013gia,Binetruy:2014zya} into universality classes according to a cosmological beta function, defined from the evolution of the inflaton with the scale factor, and the $f(R)$ models of inflation were classified in \cite{Piva:2025cqi} by the leading power of the beta function of a slow-roll parameter. In these classifications, the scale factor plays the role of the RG scale, and the beta function is defined without reference to the running of any coupling of the underlying theory. On the side of the theory, the beta functions of quadratic gravity are themselves still being discussed. Besides the standard ones, a momentum-induced running was defined in \cite{Buccio:2024hys} from the momentum dependence of amplitudes, with AF trajectories that reach the tachyon-free branch there and in \cite{Percacci:2025ehx}, and its one-loop coefficients were later shown to depend on the gauge \cite{Buccio:2025tci} (see also \cite{Kawai:2025wkp}). In spite of these results, the two lines have largely been developed separately, each with its own trajectories and its own way of obtaining the predictions, and the beta functions that sort the models of inflation have not been related to those of the underlying theory beyond specific flows. A common framework that takes any running of the $R^2$ coupling to the inflationary observables, and that tells which runnings can end inflation, is, as far as we know, still missing.

In this paper, we bring these lines together. Starting from the RG-improved action of quadratic gravity, we ask which RG trajectories of the $R^2$ coupling can inflate and end inflation, and what the CMB sees of them. Our main tool is an exact rewriting of the first-order slow-roll observables in terms of a single function, the logarithmic slope $\gamma$ of the running coupling. This map is a change of variables, valid for any $f(R)$, and its use is that it treats every trajectory in the same way, from Starobinsky to the published FP and one-loop flows, with no need to invert the potential case by case. At leading order, it identifies the inflaton with the RG time and the potential with the running coupling, so that the cosmological beta function of \cite{Kiritsis:2013gia,Binetruy:2014zya} becomes, within the RG improvement, the beta function of the logarithm of the $R^2$ coupling, which gives the universality classes of inflation a direct reading in terms of the RG flow of quadratic gravity. This work thus provides an exact link between any RG trajectory of the $R^2$ coupling and the slow-roll observables. In other words, the predictions are no longer derived flow by flow, as in previous studies, e.g., \cite{Bonanno:2018gck,Liu:2026plm}, but follow for every trajectory from the same expressions.

The map also makes the condition for a graceful exit explicit. When the running is driven by the Weyl coupling $\lambda$ at one loop, the branch on which inflation can end is fixed by the sign of a single one-loop coefficient. On the tachyon-free branch, the standard running ends inflation, while the momentum-induced one of \cite{Buccio:2024hys,Buccio:2025tci}, in the so-called minimal gauge, does not. This condition is implicit in \cite{Liu:2025nwz,Liu:2026plm}, but, to the best of our knowledge, it had not been formulated as a condition on the trajectory, and it shows that the way in which the running is defined has a direct consequence for inflation. Since the CMB only probes the running over a short interval of RG time around horizon crossing, which we call the observable window, we then sort the published trajectories by the form of their running there. We compare their exact predictions with current data, whose most recent combinations with DESI baryon acoustic oscillations (BAO) prefer a larger spectral index than that of Starobinsky inflation \cite{AtacamaCosmologyTelescope:2025blo,Balkenhol:2025wms}. Finally, we turn to the amplitude of the scalar spectrum, which the one-loop trajectories meet through their matter content \cite{Liu:2026plm}, while, for FP trajectories, it cannot come from the FRG values of the $R^2$ coupling alone.

This paper is organized as follows. In \Cref{sec:setup}, we present the action, the RG improvement and the exact map from the running coupling to the slow-roll observables. In \Cref{sec:exit}, we derive the conditions for a graceful exit. In \Cref{sec:window}, we estimate how much of the RG flow the CMB probes and sort the trajectories by their running there. In \Cref{sec:data}, we compare the exact predictions with current data, and in \Cref{sec:amplitude}, we discuss the amplitude of the scalar spectrum. In \Cref{sec:discussion}, we discuss the Weyl and Gauss-Bonnet sectors, and we conclude in \Cref{sec:conclusions}. The derivation of the exact map, that of the Gauss-Bonnet correction and the supporting tables are collected in \Cref{app:derivation,app:GB,app:tables}.

\section{\texorpdfstring{From the running coupling\\ to inflation}{From the running coupling to inflation}}
\label{sec:setup}

\subsection{Quadratic gravity and its running couplings}
\label{sec:action}

We use the action and normalization of \cite{Buccio:2024hys,Liu:2026plm},
\begin{equation}
    S=-\int d^4x\sqrt{-g}\left(\frac{R^2}{\xi(k)}+\frac{C^2}{2\lambda(k)}\right),
    \label{eq:action}
\end{equation}
with signature $(-,+,+,+)$, where $C^2$ is the square of the Weyl tensor and $\xi$ and $\lambda$ are dimensionless couplings that depend on the RG scale $k$. The action contains neither an Einstein-Hilbert (EH) term nor a cosmological constant. This is the setting of \cite{Liu:2025nwz,Liu:2026plm}, where the EH term is generated only after inflation, once the Weyl coupling becomes strong \cite{Holdom:2015kbf} (see also \cite{Ahmad:2026nmu}), and it is also the form that an action with an EH term takes at large curvature. We keep it for the main part of the paper and discuss what changes when the EH term is present in \Cref{sec:amplitude}.

Two properties of \labelcref{eq:action} simplify the analysis of the background. A flat Friedmann-Lema\^{i}tre-Robertson-Walker (FLRW) metric is conformally flat, so its Weyl tensor vanishes and the $C^2$ term does not contribute to the background equations \cite{Salvio:2018crh}. The Weyl coupling does not disappear from the problem, however, because the beta function of $\xi$ depends on $\lambda$. It affects the background through the way in which $\xi$ runs, and it also enters the perturbations. The other property concerns the Gauss-Bonnet term, which would complete the basis of curvature-squared invariants. It is a total derivative when its coefficient is constant and does not affect the field equations. Its coefficient also runs, both in perturbation theory \cite{deBerredo-Peixoto:2004cjk,Liu:2026plm} and in AS \cite{Falls:2020qhj,Knorr:2021slg}, but the term remains a total derivative as long as this coefficient depends only on the RG scale. It only enters the field equations once the RG scale is identified with the curvature, as we do below, and even then its effect on the observables is negligible in the regime that we study, which is why we leave it out of \labelcref{eq:action}. We discuss these last two points, the perturbations and the Gauss-Bonnet term, in \Cref{sec:discussion}.

The scale dependence of the couplings is given by their beta functions,
\begin{equation}
    \beta_\xi\coloneqq\frac{d\xi}{dt},
    \qquad
    \beta_\lambda\coloneqq\frac{d\lambda}{dt},
    \qquad\text{with}\qquad
    t\coloneqq\ln\frac{k}{k_0},
    \label{eq:betas}
\end{equation}
where $t$ is the RG time and $k_0$ a reference scale. A solution $\{\xi(t),\lambda(t)\}$ of the flow is an RG trajectory, although the background only depends on $\xi(t)$.

The signs of the two couplings are also important. Once an EH term is added, quadratic gravity propagates, besides the massless graviton, a massive scalar, the scalaron, and a massive spin-2 ghost \cite{Stelle:1977ry}, and, with the conventions of \labelcref{eq:action}, neither of them is a tachyon for $\xi<0$ and $\lambda>0$ \cite{Buccio:2024hys,Percacci:2025ehx}. We refer to this region as the tachyon-free branch, which is also the branch on which the Einstein frame of our map exists, as we show in \Cref{sec:exit}. The coefficient of $R^2$ in the Lagrangian is positive there, as in the Starobinsky model, and it is the branch on which the standard one-loop running was studied in \cite{Liu:2026plm}. We write the expressions of this section for $\xi<0$, in terms of $|\xi|$, and we come back to the other sign in \Cref{sec:exit}.

Our results are stated in terms of FPs and of the way in which a coupling approaches them. For a single dimensionless coupling $g$ with beta function $\beta_g\coloneqq dg/dt$, a FP is a value $g_*$ at which the coupling stops running,
\begin{equation}
    \beta_g(g_*)=0.
    \label{eq:FP}
\end{equation}
It is called Gaussian, or free, when $g_*=0$, and interacting otherwise, i.e., when the interactions, and with them the effect of quantum fluctuations on the scaling, persist at the FP. Close to a FP, the beta function can be expanded in powers of $g-g_*$. If the linear term is present, the flow and its solution are
\begin{equation}
    \beta_g\simeq-\theta\,(g-g_*),
    \qquad
    g\simeq g_*+c\,e^{-\theta t},
    \label{eq:FPlin}
\end{equation}
where $c$ is an integration constant and the so-called critical exponent is
\begin{equation}
    \theta\coloneqq-\left.\frac{\partial\beta_g}{\partial g}\right|_{g_*}.
    \label{eq:theta}
\end{equation}
In terms of the scale, ${e^{-\theta t}\propto k^{-\theta}}$, so that a coupling with $\theta>0$ reaches the FP in the UV as a power of $k$, and the corresponding direction of coupling space is called relevant. If the linear term vanishes, i.e., $\theta=0$, the direction is marginal, and the running is set by the first nonlinear term, which we take to be quadratic,
\begin{equation}
    \beta_g\simeq-b\,(g-g_*)^2,
    \qquad
    g\simeq g_*+\frac{1}{b\,t},
    \label{eq:FPmarg}
\end{equation}
at large $t$. The FP is then approached only as an inverse power of the RG time, i.e., logarithmically in $k$. An AF coupling is a marginal direction of the Gaussian FP. This is the case of the Weyl coupling \cite{Fradkin:1981iu,Avramidi:1985ki,deBerredo-Peixoto:2004cjk}, for which $\beta_\lambda\propto-\lambda^2$ and $\lambda$ vanishes as $1/t$. In AS, instead, the couplings reach an interacting FP along relevant directions, as powers of $k$. With several couplings, $\boldsymbol{g}=(g_1,\,g_2,\,\ldots)$, the critical exponents are minus the eigenvalues of the matrix $\partial\beta_{g_i}/\partial g_j$, evaluated at the FP $\boldsymbol{g}_*$, and \labelcref{eq:FPlin} holds along each of its eigendirections \cite{Percacci:2017fkn,Reuter:2019byg}.

\subsection{RG improvement and the scale identification}
\label{sec:RGimp}

The running couplings of \labelcref{eq:action} tell us how the theory changes with the RG scale, but, by themselves, they say nothing about a cosmological background. To connect the two, the RG improvement relates $k$ to a physical scale of the problem \cite{Bonanno:2001xi,Reuter:2003ca}. The idea, borrowed from particle physics, is that the leading quantum corrections to a classical result are captured by evaluating the couplings at the characteristic scale of the process. In the language of the FRG, this is the so-called decoupling mechanism, in which a physical infrared (IR) scale of the system acts as a cutoff for the fluctuations, so that the flow effectively stops there and the couplings evaluated at that scale encode the effect of the modes integrated out \cite{Platania:2020lqb,Borissova:2022mgd}.

In cosmology, the improvement has been implemented in the field equations, in their solutions and in the action \cite{Bonanno:2001xi,Reuter:2003ca,Reuter:2005kb,Hindmarsh:2011hx}, and these options are not equivalent \cite{Platania:2020lqb,Bonanno:2020bil}. Nevertheless, for quadratic gravity, several arguments single out one of them, i.e., the improvement of the action with the scale identified with the curvature, which is the choice made near an interacting FP in \cite{Bonanno:2015fga,Bonanno:2018gck,Platania:2019qvo}. The scale has to be built from a diffeomorphism-invariant quantity for the improved action to remain diffeomorphism invariant \cite{Bonanno:2018gck}. In addition, the curvature is the natural cutoff for the fluctuations on a quasi-de Sitter background \cite{Bonanno:2015fga}, and it is the choice for which the improved action is again an $f(R)$ theory \cite{Bonanno:2012jy,Hindmarsh:2012rc}. With this choice of scale, it is also the improvement at the level of the action that is consistent with the Bianchi identities \cite{Platania:2020lqb}. The same procedure is followed for the one-loop running in \cite{Liu:2025nwz,Liu:2026plm}, where the couplings are inserted as functions of the curvature before the metric is varied. We therefore adopt the identification
\begin{equation}
    k^2=R,
    \label{eq:kR}
\end{equation}
and \labelcref{eq:action} with $\xi=\xi(R)$ becomes our starting point.

The identification \labelcref{eq:kR} is defined up to a positive constant, $k^2=\kappa R$ \cite{Bonanno:2018gck}, which, for the action \labelcref{eq:action}, only shifts the origin of the RG time and can be absorbed in $k_0$. We return to $\kappa$ in \Cref{sec:amplitude}, where it enters the amplitude of the scalar spectrum once the EH term is included. With \labelcref{eq:kR}, the RG time becomes a function of the curvature. We define the dimensionless curvature
\begin{equation}
    \psi\coloneqq\frac{R}{R_0},
    \qquad
    R_0\coloneqq k_0^2,
    \qquad
    \ln\psi=2t,
    \label{eq:psi}
\end{equation}
where $R_0$ is the curvature at the reference scale and the last relation follows from \labelcref{eq:kR}. During inflation, $R>0$, and the UV corresponds to large $\psi$.

\subsection{\texorpdfstring{The logarithmic slope and the exact map}{The logarithmic slope and the exact map}}
\label{sec:map}

The quantity that connects the RG flow with inflation is the logarithmic slope of the running coupling,
\begin{equation}
    \gamma\coloneqq\frac{\beta_\xi}{2\xi}=\frac12\,\frac{d\ln|\xi|}{dt}=\frac{d\ln|\xi|}{d\ln\psi},
    \label{eq:gamma_def}
\end{equation}
where the first two expressions only involve the flow, and the last one uses \labelcref{eq:kR}. Up to a factor of two, $\gamma$ is the beta function of $\ln|\xi|$, so that it is fixed by the RG flow alone. This function is the main tool of this work, since, as we show shortly below, the spectral index and the tensor-to-scalar ratio of any trajectory can be written exactly in terms of $\gamma$ and its first derivative. The slope $\gamma$ is positive when $|\xi|$ grows toward the UV, and it vanishes when $\xi$ stops running at a finite nonzero value, as at an interacting FP. In what follows, a prime denotes a derivative with respect to $\ln\psi$.

On a flat FLRW background and on the tachyon-free branch, where $\xi=-|\xi|$, the action \labelcref{eq:action} with \labelcref{eq:kR} becomes
\begin{equation}
    S=\int d^4x\sqrt{-g}\,f(R),
    \qquad\text{with}\qquad
    f(R)=\frac{R^2}{|\xi(R)|}.
    \label{eq:S_fR}
\end{equation}
By \labelcref{eq:gamma_def}, the logarithmic derivative of this function is
\begin{equation}
    \frac{d\ln f}{d\ln\psi}=2-\gamma,
    \label{eq:dlnf}
\end{equation}
so that the logarithmic slope $\gamma$ measures how far the effective $f(R)$ is from pure $R^2$ at a given curvature.

As long as $df/dR>0$ and $d^2f/dR^2\neq0$, an $f(R)$ theory is equivalent to general relativity (GR) with the scalaron as a minimally coupled scalar field, and the equivalence is made explicit by a conformal rescaling of the metric that takes the theory from the original frame, or Jordan frame, to the Einstein frame \cite{Whitt:1984pd,Barrow:1988xh,Sotiriou:2008rp,DeFelice:2010aj}. We work in the Einstein frame, where the inflationary observables follow from the scalar potential $V(\phi)$ through the standard slow-roll expressions. We collect the steps in \Cref{app:derivation} and quote here the results. In units of the reduced Planck mass of the Einstein frame, the potential of the canonically normalized scalaron $\phi$ is
\begin{equation}
    V=\frac{|\xi|}{4}\,\frac{1-\gamma}{(2-\gamma)^2},
    \label{eq:V_exact}
\end{equation}
where the right-hand side is evaluated at the curvature that the field redefinition associates with $\phi$, so that the potential is given parametrically in terms of the curvature. A positive potential needs $\gamma<1$. For a constant coupling, $\gamma=0$ and the potential is exactly flat, which reflects the scale invariance of pure $R^2$ gravity. It is the running of $\xi$ that tilts the potential and allows inflation to end.

Its slope and the first slow-roll parameter are
\begin{equation}
    \frac{V_{,\phi}}{V}=\sqrt{\frac23}\,\frac{\gamma}{1-\gamma},
    \qquad
    \epsilon_V\coloneqq\frac12\left(\frac{V_{,\phi}}{V}\right)^2=\frac{\gamma^2}{3(1-\gamma)^2},
    \label{eq:eps}
\end{equation}
exactly, so $\epsilon_V$ depends only on the local slope of the coupling, and the end of inflation, determined by the moment at which $\epsilon_V\sim\mathcal{O}(1)$, is then a condition on $\gamma$ alone. The second slow-roll parameter, $\eta_V\coloneqq V_{,\phi\phi}/V$, also contains $\gamma'$ but no higher derivative, and we refer again to \Cref{app:derivation} for its expression.

With the first-order expressions \cite{Baumann:2022mni}
\begin{equation}
    n_s-1=2\eta_V-6\epsilon_V,
    \qquad
    r=16\epsilon_V,
    \label{eq:sr_first}
\end{equation}
the spectral index and the tensor-to-scalar ratio are then given by
\begin{align}
    n_s-1&=\frac43\,\frac{\gamma'}{(1-\gamma)^2\left(1-\gamma-\frac{\gamma'}{2-\gamma}\right)}-\frac23\,\frac{\gamma^2}{(1-\gamma)^2},
    \nonumber\\
    r&=\frac{16}{3}\,\frac{\gamma^2}{(1-\gamma)^2}.
    \label{eq:ns_r_exact}
\end{align}
These expressions are of first order in the slow-roll parameters, as usual, but they are exact in $\gamma$ and $\gamma'$, as are \labelcref{eq:eps} and the expression for $N$ below, which is what allows us to follow a trajectory up to the end of inflation, where $\gamma$ is no longer small.

To compare with observations, we also need the number of e-folds $N$ between the horizon crossing of the pivot scale of the CMB data and the end of inflation, and the amplitude of the scalar spectrum, $A_s$. In the first one, the term in $\gamma'$ is a total derivative, and we find
\begin{align}
    N&=3\int_{t_\mathrm{end}}^{t_N}dt\,\frac{(1-\gamma)^2}{\gamma}-\frac34\,\ln\frac{\gamma_N(2-\gamma_N)}{\gamma_\mathrm{end}(2-\gamma_\mathrm{end})},
    \label{eq:N_exact}\\
    A_s&=\left.\frac{V}{24\pi^2\epsilon_V}\right|_{t_N}=\frac{|\xi_N|}{32\pi^2}\,\frac{(1-\gamma_N)^3}{\gamma_N^2\,(2-\gamma_N)^2},
    \label{eq:As_exact}
\end{align}
where $t_N$ is the RG time at which the CMB scales cross the horizon, $\gamma_N\coloneqq\gamma(t_N)$ and $\xi_N\coloneqq\xi(t_N)$, while $t_\mathrm{end}$ and $\gamma_\mathrm{end}$ refer to the end of inflation.

\Crefrange{eq:V_exact}{eq:As_exact} hold for any $f(R)$ for which the Einstein frame exists, with $|\xi|\equiv R^2/f$ and $\gamma$ defined by \labelcref{eq:dlnf}, and the RG only enters through the relation \labelcref{eq:gamma_def} between $\gamma$ and the beta function. In this sense, the map is a change of variables in the Einstein-frame description of $f(R)$ inflation \cite{Sotiriou:2008rp,DeFelice:2010aj}. The slow-roll parameters of a generic $f(R)$ were already written as functions of $R$ in \cite{Miranda:2018jhu}, and the advantage of the variables used here is that the observables are given directly by the running coupling and its first two logarithmic derivatives at horizon crossing, with a single integral for $N$. Any trajectory $\xi(t)$, perturbative or functional, known in closed form or only numerically, is taken to its predictions by the same steps and with no need to invert the field redefinition to write $V(\phi)$ explicitly. The Starobinsky model enters in the same way, as the $f(R)$ with
\begin{equation}
    |\xi|_\mathrm{Starobinsky}=\frac{12M_0^2}{1+6M_0^2/R},
    \label{eq:xi_Staro}
\end{equation}
where $M_0$ is the scalaron mass, and we use this model as a benchmark throughout the paper.

\subsection{The inflaton as the RG time at leading order}
\label{sec:LO}

The exact expressions become much simpler in the regime that the CMB probes. By \labelcref{eq:ns_r_exact}, the bound $r<0.034$ \cite{Balkenhol:2025wms} means that $\gamma_N<0.074$ at horizon crossing, and the measured tilt makes $|\gamma'|$ of order $10^{-2}$, so an expansion in $\gamma$ and $\gamma'$ is justified there. Keeping the leading terms, the background is described by
\begin{subequations}
\label{eq:LO}
\begin{equation}
    \phi\simeq\sqrt6\,t,
    \qquad
    V\simeq\frac{|\xi(t)|}{16},
    \label{eq:LO_bg}
\end{equation}
and the observables by
\begin{align}
    n_s-1&\simeq\frac23\left(2\gamma'-\gamma^2\right),
    &
    r&\simeq\frac{16}{3}\gamma^2,
    \label{eq:LO_obs}\\
    N&\simeq3\int_{t_\mathrm{end}}^{t_N}\frac{dt}{\gamma},
    &
    A_s&\simeq\frac{|\xi|}{128\pi^2\gamma^2}.
    \label{eq:LO_NA}
\end{align}
\end{subequations}
In the tilt, $n_s-1$, we keep the term $-\gamma^2$, which is the only one left when $\gamma$ is constant. When $\gamma'$ is of order $\gamma$, this term is of the same order as the corrections in $\gamma\gamma'$ that we drop. This is the case for a relevant direction of an interacting FP, along which $\gamma$ decreases exponentially toward the UV at a rate set by the critical exponent. \Cref{eq:LO_obs} then gives $n_s$ up to corrections of a few times $10^{-3}$, of the order of the current uncertainty on $n_s$ \cite{AtacamaCosmologyTelescope:2025blo,Balkenhol:2025wms}. Similarly, the identification \labelcref{eq:LO_bg} holds over the observable window, while, over the whole of inflation, $\phi$ and $\sqrt6\,t$ can differ, as the first relation of \labelcref{eq:dphidL} shows.

This identification is the simplest way to state what the RG improvement does. At leading order, the inflaton is the RG time, up to the factor $\sqrt6$ and a shift of its origin, and the potential is the running coupling itself, so that, for $\gamma>0$, rolling down the potential is flowing along the RG trajectory toward the IR. The observables \labelcref{eq:LO_obs} then have a direct meaning in terms of the flow, since $r$ measures the size of $\gamma$ at horizon crossing and $n_s$ how fast it changes there. This reading is the one used in \cite{Salvio:2014soa,Liu:2026plm} for their respective flows, and here it follows for any running coupling as the leading order of \labelcref{eq:V_exact,eq:ns_r_exact}. We use \labelcref{eq:LO} to interpret the results and to sort the trajectories, while the numbers that we compare with data are obtained from the exact expressions, because $\gamma$ is not small near the end of inflation, and this affects the relation between $N$ and the crossing time $t_N$.

\section{\texorpdfstring{Which trajectories\\ can end inflation}{Which trajectories can end inflation}}
\label{sec:exit}

The map of \Cref{sec:setup} turns every RG trajectory of the $R^2$ coupling into a model of inflation. Such a model is acceptable only if the slow roll ends, which, as we saw, does not happen for a constant coupling. The first question is thus which trajectories can end inflation, and, with the map, this requirement becomes a condition on the running itself.

\begin{table*}[t]
    \centering
    \renewcommand{\arraystretch}{1.6}
    \footnotesize
    \setlength{\tabcolsep}{6pt}
    \begin{tabular}{l*{3}{>{\centering\arraybackslash}p{0.85cm}}*{2}{>{\centering\arraybackslash}p{2.7cm}}}
        \toprule
        \textbf{Running} & $A$ & $B$ & $C$ & \textbf{Root on} $\xi<0$ & $\gamma$ \textbf{on} $\xi<0$ \\
        \midrule
        Standard ($\mu$) & $-10$ & $5$ & $-5/36$ & none & $>0$ everywhere \\
        Momentum-induced ($p$, minimal gauge) & $70$ & $1$ & $-1/36$ & $\xi\simeq-35.3\lambda$ & $<0$ for $|\xi|<35.3\lambda$ \\
        \bottomrule
    \end{tabular}
    \caption{Coefficients of \labelcref{eq:oneloop} and their consequence on the tachyon-free branch. The coefficients are taken from Eqs. (3) and (15) of \cite{Buccio:2024hys}. The standard running is studied in \cite{Liu:2026plm}, which also compares it with the momentum-induced one used in \cite{Liu:2025nwz}. The momentum-induced coefficients hold in the minimal gauge of \cite{Buccio:2025tci}. The root on $\xi<0$ is that of $\beta_\xi$ at fixed $\lambda$.}
    \label{tab:oneloop}
\end{table*}

\subsection{Conditions for a graceful exit}
\label{sec:exit_general}

We define the end of inflation by $\epsilon_V=1$, and this is what we mean by a graceful exit in what follows. Since, by \labelcref{eq:eps}, $\epsilon_V$ depends only on $\gamma$, this happens at the same value of the logarithmic slope for every trajectory, i.e.,
\begin{equation}
    \gamma_\mathrm{end}=\frac{3-\sqrt3}{2}\simeq0.634,
    \label{eq:gamma_end}
\end{equation}
so that, within our map, the end of inflation is universal, and it takes place when the coupling runs fast enough.

Whether a trajectory gets there depends on the direction in which the field rolls. As long as $\phi$ grows with the curvature, the sign of $V_{,\phi}$ is the sign of $\gamma$ by \labelcref{eq:eps}. For $0<\gamma<1$, the field rolls to smaller $\phi$, i.e., to smaller curvature, and thus into the IR of the RG flow, and inflation ends if $\gamma$ grows along the way until it reaches $\gamma_\mathrm{end}$. The necessary conditions for a graceful exit are therefore
\begin{subequations}
\label{eq:exit}
\begin{align}
    \gamma&>0,
    \label{eq:exit_sign}\\
    \gamma'&<0,
    \label{eq:exit_slope}
\end{align}
\end{subequations}
so that $|\xi|$ grows with $k$ while its logarithmic slope decreases. If instead $\gamma<0$, the field rolls into the UV and \labelcref{eq:eps} gives $\epsilon_V<1/3$, so that $\epsilon_V$ never reaches one and inflation does not end. The condition \labelcref{eq:exit_sign} has to hold along the whole roll and \labelcref{eq:exit_slope} at least on the approach to $\gamma_\mathrm{end}$, where, for $\gamma<1$, it also ensures that $\phi$ grows with the curvature, by the first relation of \labelcref{eq:dphidL}.

These two conditions already sort the possible trajectories before any data are used. A trajectory on which $|\xi|$ decreases with $k$ fails \labelcref{eq:exit_sign}, since it has $\gamma<0$ and rolls into the UV without exit. This is what happens when $\xi$ itself reaches the Gaussian FP, $\xi\to0$, as on one of the UV FPs found in \cite{Copeland:2013vva}. A coupling that runs as a pure power of $k$ is the borderline case of \labelcref{eq:exit_slope}, with $\gamma'=0$ and a constant $\gamma=\gamma_0$. It corresponds to $f\propto R^{2-\gamma_0}$, as in \cite{Codello:2014sua} when the EH term is neglected, for which $\epsilon_V$ is constant and inflation does not end. The second condition fails when $\gamma$ is positive but grows with $k$. Another simple illustration is a coupling that has no FP and reaches a Landau pole at $t=t_L$, for which $d|\xi|/dt\propto|\xi|^2$ gives $\gamma=1/(2(t_L-t))$, so that $\epsilon_V$ decreases along the roll and never reaches one.

The trajectories that do satisfy \labelcref{eq:exit} are those on which $|\xi|$ grows toward the UV with a decreasing logarithmic slope. This is the case of a relevant direction of an interacting FP \cite{Bonanno:2015fga,Platania:2019qvo}, on which $|\xi|$ approaches its FP value as a power of $k$ and which includes the Starobinsky model, and of the trajectories of \cite{Liu:2026plm} in the regime $|\xi|\ll\lambda$, on which $\lambda$ is AF and $|\xi|$ approaches a constant logarithmically. It is also the case of a coupling that keeps growing as a power of the RG time, $|\xi|\propto t^m$, a case that we call unbounded growth, in which $|\xi|$ never approaches a finite value but its slope $\gamma=m/(2t)$ still decreases.

\subsection{\texorpdfstring{Graceful exit at one loop}{Graceful exit at one loop}}
\label{sec:oneloop}

The conditions \labelcref{eq:exit} are general. To see what they imply in practice, let us apply them to the perturbative running of quadratic gravity, for which the beta functions are known. The curvature-squared terms in \labelcref{eq:action} are multiplied by $1/\xi$ and $1/(2\lambda)$, so $\xi$ and $\lambda$ count loops in the same way as $g^2$ does in a gauge theory, and the loop expansion requires both couplings to be small. At one loop, the beta function of $\xi$ is quadratic in the two couplings \cite{Fradkin:1981iu,Avramidi:1985ki,deBerredo-Peixoto:2004cjk,Buccio:2024hys},
\begin{equation}
    (4\pi)^2\beta_\xi=A\lambda^2+B\lambda\xi+C\xi^2,
    \label{eq:oneloop}
\end{equation}
where $A$, $B$ and $C$ are numbers. Their values depend on how the running is defined, and \Cref{tab:oneloop} collects the two sets that have been used for inflation so far. The standard one, also known as the $\mu$-running, is obtained from the dependence of the renormalized couplings on the renormalization scale $\mu$. The momentum-induced one, also known as the $p$-running, proposed in \cite{Buccio:2024hys} as the physical running, is defined from the dependence of amplitudes on the external momenta, and its coefficients have been shown to depend on the gauge \cite{Buccio:2025tci}, with the values of \Cref{tab:oneloop} corresponding to what is known there as the minimal gauge. Following \cite{Liu:2025nwz}, we apply to it the same identification \labelcref{eq:kR} as to the standard one. We take \labelcref{eq:oneloop} and these values as an input, and, in what follows, we keep $A$, $B$ and $C$ general to see what the exit conditions require of them.

Through \labelcref{eq:gamma_def,eq:oneloop}, $\gamma$ depends on $\lambda$ as well as on $\xi$, so the exit conditions involve the running of the Weyl coupling, which has a beta function of its own. With $N_V$ vectors, $N_F$ Weyl fermions and $N_S$ conformally coupled real scalars, the one of the standard running is \cite{Fradkin:1981iu,Avramidi:1985ki,Liu:2026plm}
\begin{equation}
    (4\pi)^2\beta_\lambda=-\mathcal{N}\lambda^2,
    \qquad
    \mathcal{N}=\frac{133}{10}+\frac{N_V}{5}+\frac{N_F}{20}+\frac{N_S}{60},
    \label{eq:beta_lambda}
\end{equation}
whose solution is
\begin{equation}
    \lambda(t)=\frac{\lambda_0}{1+\lambda_\mathrm{tH}\,t},
    \qquad
    \lambda_\mathrm{tH}\coloneqq\frac{\mathcal{N}\lambda_0}{(4\pi)^2},
    \label{eq:lambda_t}
\end{equation}
with $\lambda_0\coloneqq\lambda(0)$. Following \cite{Liu:2026plm}, we refer to $\lambda_\mathrm{tH}$ as the 't Hooft-like coupling. As also noted there, for the momentum-induced running, the gravitational part of $\mathcal{N}$ is $1617/90$ instead of $133/10$, and $\beta_\lambda$ has an additional term in $\lambda\xi$, which is negligible for $|\xi|\ll\lambda$. The Weyl coupling is thus AF and decays logarithmically in $k$, at a rate set by the matter content through $\mathcal{N}$. In the regime $|\xi|\ll\lambda$, the $A$ term dominates \labelcref{eq:oneloop}, so that the running of $\xi$ is driven by $\lambda$.

Along any trajectory driven by $\lambda$, the exit conditions \labelcref{eq:exit} become a condition on the sign of $A$. Since \labelcref{eq:gamma_def} gives
\begin{equation}
    \gamma\simeq\frac{A\lambda^2}{32\pi^2\,\xi},
    \label{eq:gamma_A}
\end{equation}
the condition \labelcref{eq:exit_sign} then only holds if $\xi$ has the sign of $A$. The condition \labelcref{eq:exit_slope} holds as well, since the logarithmic derivative of \labelcref{eq:gamma_A},
\begin{equation}
    \frac{\gamma'}{\gamma}=\frac{\beta_\lambda}{\lambda}-\frac{\beta_\xi}{2\xi}\simeq-\frac{\mathcal{N}\lambda}{(4\pi)^2}-\frac{A\lambda^2}{2(4\pi)^2\,\xi},
    \label{eq:gammadot_A}
\end{equation}
is a sum of two negative terms once $A/\xi>0$ and $\lambda>0$. We thus find that, for a trajectory driven by $\lambda$ at one loop and with the identification \labelcref{eq:kR}, inflation can end only on the branch on which
\begin{equation}
    \mathrm{sgn}\,\xi=\mathrm{sgn}\,A.
    \label{eq:sign_rule}
\end{equation}

The condition itself only uses \labelcref{eq:gamma_def,eq:exit,eq:oneloop} together with the AF behavior of $\lambda$, and it becomes restrictive once it is combined with the domain of the map of \Cref{sec:setup}. The Einstein frame of \Cref{app:derivation} exists for $df/dR>0$, which, for the action \labelcref{eq:action} and $\gamma<2$, means $\xi<0$, so the branch on which the scalaron description is available is the tachyon-free one. On this branch, \labelcref{eq:sign_rule} thus requires a negative coefficient, $A<0$.

The trajectory behind this condition can be written in closed form, and it is the one that we use for the one-loop running in the rest of the paper. With \labelcref{eq:lambda_t}, the $A$ term of \labelcref{eq:oneloop} integrates to the solution that was studied in \cite{Liu:2026plm},
\begin{equation}
    \xi(t)=\frac{A\lambda_0^2}{(4\pi)^2}\,\frac{t}{1+\lambda_\mathrm{tH}\,t},
    \label{eq:xi_t}
\end{equation}
\looseness=-1
with the origin of $t$ at the zero of $\xi$. Along this solution, $|\xi|/\lambda=|A|\lambda_\mathrm{tH}\,t/\mathcal{N}$. For the large $\mathcal{N}$ that the amplitude requires in \Cref{sec:size}, this ratio stays small from horizon crossing to the end of inflation, and the $B$ and $C$ terms only matter at $t\sim\mathcal{N}/(|A|\lambda_\mathrm{tH})$, far into the UV of the observable window. The corresponding logarithmic slope is
\begin{equation}
    \gamma=\frac{1}{2\,t\,(1+\lambda_\mathrm{tH}\,t)},
    \label{eq:gamma_LA}
\end{equation}
which is the same for both signs of $A$. It is positive and decreasing for $t>0$, where $\xi$ has the sign of $A$, as \labelcref{eq:sign_rule} requires. With it, the map reproduces the results of their study, from the potential to the end of inflation.

\begin{figure}[t]
    \centering
    \includegraphics[width=0.97\columnwidth]{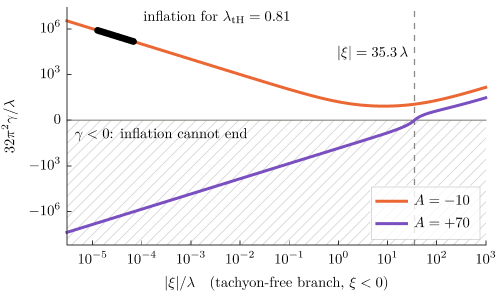}
    \caption{Logarithmic slope $\gamma$ of the $R^2$ coupling on the tachyon-free branch, $\xi<0$, in units of $\lambda/(32\pi^2)$ and as a function of $|\xi|/\lambda$, from \labelcref{eq:oneloop} with the coefficients of \Cref{tab:oneloop}. With the standard running ($A=-10$), $\gamma>0$ everywhere, while with the momentum-induced running in the minimal gauge ($A=+70$), $\gamma<0$ for $|\xi|<35.3\lambda$, where inflation cannot end. The thick segment marks the range of $|\xi|/\lambda$ over which the representative trajectory of \cite{Liu:2026plm}, with $\lambda_\mathrm{tH}=0.81$, inflates.}
    \label{fig:signA}
\end{figure}

Applied to the two runnings of \Cref{tab:oneloop}, which differ in the sign of $A$, the condition \labelcref{eq:sign_rule} gives opposite answers. With the standard running, $A=-10$ and the condition is met. In fact, since $B>0$ and $C<0$, the other two terms of \labelcref{eq:oneloop} are also negative for $\xi<0$ and $\lambda>0$, as noted in \cite{Liu:2026plm}, so that $\gamma>0$ on the whole tachyon-free branch, as shown in \Cref{fig:signA}, and the trajectories of their study inflate and end inflation there. With the momentum-induced running in the minimal gauge, $A=70$ and the condition is not met. In this case, $\gamma<0$ on the tachyon-free branch for $|\xi|$ below the root $\xi\simeq-35.3\lambda$ of \labelcref{eq:oneloop}, so that a trajectory driven by $\lambda$ rolls into the UV and inflation does not end. Since the root only fixes the ratio $|\xi|/\lambda$, it lies within the one-loop regime whenever both couplings are small. In terms of \labelcref{eq:xi_t,eq:gamma_LA}, the whole interval in which $\gamma$ takes inflationary values lies at $t>0$, where the coupling is positive, and the trajectory enters the tachyon-free branch only below $t=0$, where it has $\gamma<0$. This agrees with \cite{Percacci:2025ehx}, where a trajectory that starts at $\xi<0$ reaches $\xi=0$ toward the UV. In other words, these trajectories inflate on the other branch, $\xi>0$, where \labelcref{eq:sign_rule} is satisfied but the Einstein frame does not exist, and the map cannot be applied.

These results are consistent with \cite{Liu:2025nwz}, where inflation is obtained with the momentum-induced running in a positive-$\xi$ construction. Since, by \labelcref{eq:gamma_LA}, $\gamma$ does not depend on $A$, the two runnings give the same $n_s$ and $r$ at fixed $\lambda_\mathrm{tH}$ and $N$, as found in \cite{Liu:2026plm}, and they only differ in the branch on which the trajectories inflate. As noted there, the construction of \cite{Liu:2025nwz} requires its own sign convention for the scalaron. Such a change of convention, i.e., $\xi\to-\xi$ together with the sign of the $R^2$ term, also changes the sign of $A$, so that \labelcref{eq:sign_rule} reads the same in any convention.

In this sense, whether a trajectory driven by $\lambda$ has a graceful exit on the tachyon-free branch depends on how the running is defined, through the sign of $A$. Since the momentum-induced value is also gauge dependent \cite{Buccio:2025tci}, a gauge-independent determination of this sign is the input that would settle it.

\section{What the CMB sees of the running}
\label{sec:window}

For a trajectory that ends inflation, the CMB only probes the few e-folds around the horizon crossing of the observable scales. What it can tell about the running therefore depends on how much of the RG flow those e-folds cover, i.e., on the size of the observable window.

\begin{table*}[t]
    \centering
    \renewcommand{\arraystretch}{1.7}
    \footnotesize
    \setlength{\tabcolsep}{5pt}
    \begin{tabular}{@{}llllllp{3.6cm}@{}}
        \toprule
        \textbf{Running} & $\beta=d|\xi|/dt$ & $V(\phi)$ & $n_s-1$ & $r$ & \textbf{Class} \cite{Binetruy:2014zya} & \textbf{Examples} \\
        \midrule
        Relevant direction & $\theta\,(\xi_\infty-|\xi|)$ & $V_0\left[1-c\,e^{-\theta\phi/\sqrt6}\right]$ & $-\frac{2}{N}$ & $\frac{48}{\theta^2N^2}$ & II & Starobinsky ($\theta=2$); \cite{Bonanno:2015fga,Platania:2019qvo} \\
        Marginal direction & $\propto(\xi_\infty-|\xi|)^{1+1/n}$ & $V_0\left[1-c\,(\sqrt6/\phi)^{n}\right]$ & $-\frac{2(n+1)}{(n+2)N}$ & $\propto N^{-\frac{2(n+1)}{n+2}}$ & $\mathrm{Ib}(n+1)$ & $n=1$: one loop \cite{Liu:2025nwz,Liu:2026plm} \\
        Unbounded growth\vphantom{$\left[e^{\sqrt6}\right]$} & $\propto|\xi|^{1-1/m}$ & $\propto\phi^m$ & $-\frac{m+2}{2N}$ & $\frac{4m}{N}$ & $\mathrm{Ib}(1)$ & $m=1$: \cite{Rinaldi:2015yoa} \\
        Constant $\gamma$\vphantom{$\left[e^{\sqrt6}\right]$} & $2\gamma_0|\xi|$ & exponential & $-\frac23\,\gamma_0^2$ & $8(1-n_s)$ & $\mathrm{Ib}(0)$ & no exit \\
        Maximum of $|\xi|$\vphantom{$\left[e^{\sqrt6}\right]$} & changes sign & hilltop & $\frac43\,\gamma'$ & set by the exit & $\mathrm{Ia}(1)$ & \cite{Liu:2026plm}, outside the window \\
        \bottomrule
    \end{tabular}
    \caption{Types of running of the $R^2$ coupling in the observable window and their predictions at leading order in $\gamma$, from \labelcref{eq:LO}. The second column gives $\beta$ as a function of $|\xi|$ along the trajectory. Here $\xi_\infty$ is the plateau value of $|\xi|$, $\theta$ the critical exponent (power-law approach), $n$ the power of the RG time in a logarithmic approach ($n=1$ for a double zero of $\beta$, as at one loop, where $\beta\propto\lambda^2\to0$ for $|\xi|\ll\lambda$), $m$ the power of the growth and $\gamma_0$ a constant slope. In the potentials, $V_0=\xi_\infty/16$ and $c$ sets the size of the deviation from the plateau.}
    \label{tab:classes}
\end{table*}
\subsection{The observable window}
\label{sec:window_dt}

The measured multipoles extend from $\ell\approx2$ to $\ell\approx2500$ \cite{Planck:2018jri}, and since $\ell$ is proportional to the comoving wavenumber, these scales leave the horizon within
\begin{equation}
    \Delta N\approx\ln\frac{2500}{2}\approx7
    \label{eq:DeltaN}
\end{equation}
e-folds. To translate this into RG time, we use the leading order \labelcref{eq:LO}. From \labelcref{eq:LO_NA},
\begin{equation}
    dt\simeq\frac{\gamma}{3}\,dN,
    \label{eq:dt_dN}
\end{equation}
so that one e-fold costs $\gamma/3$ units of RG time. In other words, the flatter the running, the less of the flow an e-fold covers. With \labelcref{eq:LO_obs}, the window spans
\begin{equation}
    \Delta t\approx\frac{\Delta N}{3}\,\gamma_N\approx\sqrt{r},
    \label{eq:Deltat}
\end{equation}
i.e., $\Delta t\lesssim0.2$ for any $r$ allowed by the current bound \cite{Balkenhol:2025wms}.

By the definition \labelcref{eq:betas} of the RG time, the RG scale changes by about $20\%$ across the observable window, a small part of its change over the whole of inflation. On such a short interval, $\gamma(t)$ is well described by its value and its slope, which, by \labelcref{eq:LO_obs}, are what $r$ and $n_s$ measure. The CMB is therefore sensitive to the local form of the running at horizon crossing. What the trajectory does further in the UV does not enter the observables, and the part between the window and the end of inflation enters only through $N$, which fixes the position of the window along the trajectory.

\subsection{Types of running}
\label{sec:types}

\begin{figure*}[t]
    \centering
    \includegraphics[width=0.97\textwidth]{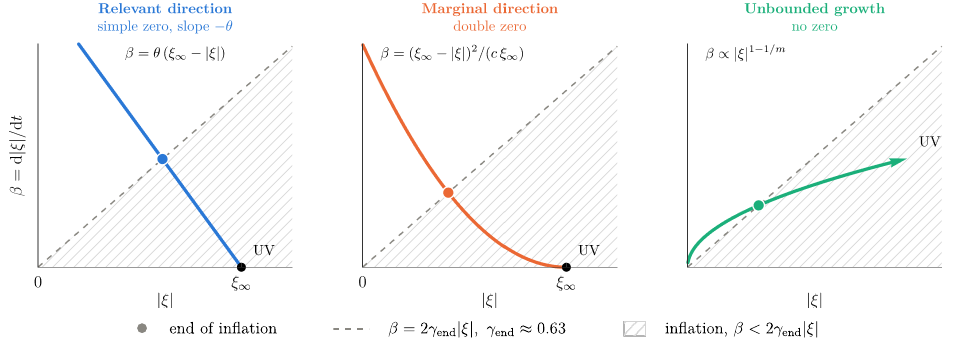}
    \caption{The beta function $\beta=d|\xi|/dt$ against $|\xi|$ for the three types of running in the window that end inflation, with a simple zero of slope $-\theta$ for a relevant direction, a double zero with coefficient $1/(c\,\xi_\infty)$ for a marginal direction, and no zero for unbounded growth. Inflation takes place in the hatched region below the dashed line $\beta=2\gamma_\mathrm{end}|\xi|$, where $\gamma<\gamma_\mathrm{end} \approx 0.63$, and ends where $\beta$ crosses this line.}
    \label{fig:classes}
\end{figure*}

How the coupling runs locally is set by the behavior of its beta function in the region of coupling space that the window covers. Since we work with $|\xi|$, the natural quantity is the beta function of $|\xi|$, which, for $\xi<0$, reads
\begin{equation}
    \beta\coloneqq\frac{d|\xi|}{dt}=-\beta_\xi=2\gamma|\xi|,
    \label{eq:beta_abs}
\end{equation}
and is positive when $|\xi|$ grows toward the UV. We write it as a function of $|\xi|$ along the trajectory. The three kinds of trajectory that end inflation in \Cref{sec:exit_general}, i.e., a relevant direction, a marginal direction and unbounded growth, then correspond to three different behaviors of $\beta$. These are listed with their leading-order predictions in \Cref{tab:classes} and sketched in \Cref{fig:classes}.

A relevant direction is the case \labelcref{eq:FPlin} applied to $|\xi|$. Here, $\beta$ vanishes linearly at the FP value of the coupling, which we denote by $\xi_\infty$, i.e., $\beta\simeq\theta\,(\xi_\infty-|\xi|)$ has a simple zero with slope $-\theta$. Its solution is
\begin{equation}
    |\xi|=\xi_\infty\left(1-c\,e^{-\theta t}\right),
    \label{eq:relevant}
\end{equation}
so that the coupling approaches $\xi_\infty$ as a power of $k$, as it does near the interacting FP of AS. When $\xi$ is instead dragged by an AF coupling, $\beta$ has a zero of higher order at the plateau value $\xi_\infty$. For a zero of the form $\beta\propto(\xi_\infty-|\xi|)^{1+1/n}$, the solution of the flow is
\begin{equation}
    |\xi|=\xi_\infty\left(1-c\,t^{-n}\right),
    \label{eq:AFdriven}
\end{equation}
i.e., the approach is a power of the RG time, logarithmic in $k$. For $n=1$, i.e., a double zero, $|\xi|$ inherits the $1/t$ running of the marginal coupling in \labelcref{eq:FPmarg}. This is what happens at one loop, where $\xi$ is driven by the Weyl coupling of \Cref{sec:oneloop}. For any $n$, the slope of $\beta$ vanishes at $\xi_\infty$, i.e., $\theta=0$, and we call this type of running a marginal direction. Here, $\xi_\infty$ is a plateau of the trajectory and need not be a FP of the full flow, since the marginal coupling is $\lambda$. In both cases, the constant $c$ measures the size of the deviation from $\xi_\infty$. If $\beta$ has no zero at a finite $|\xi|>0$ and $\beta/|\xi|$ decreases as $|\xi|$ grows, $|\xi|$ grows without bound, e.g., as $|\xi|\propto t^m$.

Two further cases complete the list. The first one is that of a constant $\gamma$, for which, as we saw, inflation does not end. The second one occurs near a maximum of $|\xi|$, where the potential is of hilltop type, i.e., the inflaton rolls away from a maximum, and the observables depend on how the trajectory continues toward the exit.

The predictions of \Cref{tab:classes} follow from \labelcref{eq:LO} and can be understood in simple terms. The tensor-to-scalar ratio is fixed by the size of $\gamma_N$. For the tilt, \labelcref{eq:dt_dN} gives $\gamma'\simeq[3/(2\gamma)]\,d\gamma/dN$, so that \labelcref{eq:LO_obs} becomes
\begin{equation}
    n_s-1\simeq2\,\frac{d\ln\gamma}{dN}-\frac23\gamma^2,
    \label{eq:ns_dN}
\end{equation}
so $n_s$ measures, up to the $\gamma^2$ term, how fast $\gamma$ changes per e-fold. For a relevant direction, $\gamma$ falls exponentially in $t$, while, for a marginal direction, $\gamma\propto t^{-(n+1)}$ falls more slowly. The two cases give, respectively,
\begin{align}
    \text{Relevant direction:}&\quad\gamma_N\simeq\frac{3}{\theta N},
    \nonumber\\
    \text{Marginal direction:}&\quad\gamma_N\propto N^{-\frac{n+1}{n+2}}.
    \label{eq:gammaN}
\end{align}
A relevant direction therefore has a tilt $-2/N$ for any $\theta$, with $\theta$ entering only $r$, as found in \cite{Bonanno:2018gck}, while, for a marginal direction, the tilt is smaller in size and $r$ decreases more slowly with $N$. In this case, $r$ also depends on the constant $c$, which drops out for a relevant direction because there it can be absorbed in a shift of $t$.

The same reasoning explains why the spectral index of the one-loop trajectories does not depend on the definition of the running, as found in \cite{Liu:2026plm}. For $|\xi|\ll\lambda$, the solutions \labelcref{eq:lambda_t,eq:xi_t} give
\begin{equation}
    \xi_\infty-|\xi|=\frac{|A|}{\mathcal{N}}\,\lambda,
    \label{eq:plateau_dist}
\end{equation}
so that $|\xi|$ approaches its plateau at the rate at which $\lambda$ goes to zero. For the beta function \labelcref{eq:beta_abs}, this implies
\begin{equation}
    \beta\simeq\frac{|A|\lambda^2}{(4\pi)^2}=\frac{\mathcal{N}^2}{(4\pi)^2|A|}\,(\xi_\infty-|\xi|)^2,
    \label{eq:beta_oneloop}
\end{equation}
which has the quadratic form of \labelcref{eq:FPmarg}. A different set of coefficients changes $A$, and with it the height of the plateau, but not this form, which is inherited from the logarithmic running of $\lambda$. Hence, whenever $|\xi(t)|$ has the form \labelcref{eq:xi_t}, the running is a marginal direction with
\begin{equation}
    n=1,
    \qquad
    c=\frac{1}{\lambda_\mathrm{tH}},
    \qquad
    n_s-1\simeq-\frac{4}{3N},
    \label{eq:oneloop_class}
\end{equation}
for any $A$, while $r$ depends on the matter content through the constant $c$.

\subsection{Relation to universality classes and attractors}
\label{sec:classes_rel}

The potentials of \Cref{tab:classes} are those of known models of inflation. So far, these models have been organized by classifications that make no reference to the running of any coupling, i.e., the universality classes defined from a cosmological beta function and the $\alpha$-attractors. Remarkably, when written in terms of $\gamma$, each of them becomes a statement about the RG flow of quadratic gravity. A single function, the logarithmic slope of the $R^2$ coupling, thus connects the published FP and one-loop trajectories with one another and with the classes into which the models of inflation are sorted.

In the classification of \cite{Kiritsis:2013gia,Binetruy:2014zya}, the slow-roll dynamics of a single field is written as an RG-like equation, in which the scale factor $a$ plays the role of the RG scale, and the evolution of the inflaton with $\ln a$ defines a cosmological beta function, $\beta_c$. In our case, at first order in slow roll and at leading order in $\gamma$, \labelcref{eq:eps} gives
\begin{equation}
    \beta_c\coloneqq\frac{d\phi}{d\ln a}\simeq-\frac{V_{,\phi}}{V}\simeq-\sqrt{\frac23}\,\gamma=-\frac{\beta_\xi}{\sqrt6\,\xi},
    \label{eq:beta_c}
\end{equation}
i.e., this cosmological beta function is, up to a normalization, the beta function of $\ln|\xi|$. Accordingly, their expressions for $r$ and $n_s$ coincide with \labelcref{eq:LO_obs}.

In their classification, models are sorted into universality classes by the way in which $\beta_c$ approaches zero, i.e., in which the background approaches de Sitter space. In their class II, it does so exponentially in $\phi$. In their class I, it does so as a power, either of the distance to a zero of $\beta_c$ at finite $\phi$ (class Ia) or of $1/\phi$ at large $\phi$ (class Ib), with the power indicated in brackets in \Cref{tab:classes}. Since $\phi\simeq\sqrt6\,t$ as well, the class of a model is the way in which $\gamma$ depends on the RG time in the window, and the corresponding column of the table follows. Within the RG improvement, each class then corresponds to a behavior of the flow of quadratic gravity, i.e., a relevant direction of an interacting FP for class II and a marginal direction for class $\mathrm{Ib}(n+1)$.

The classification of the $f(R)$ models of inflation of \cite{Piva:2025cqi} also applies here, since, as stated above, $R^2/|\xi(R)|$ is an $f(R)$. It is based on the beta function of a slow-roll parameter that in our variables is $\gamma/3$ at leading order, and on its expansion in integer powers of that parameter. For a relevant direction, this beta function starts at quadratic order, and, for unbounded growth, at cubic order, so that both types of running fall into classes of \cite{Piva:2025cqi}. A marginal direction gives instead a non-integer leading power, which lies between the two. It is therefore a case that an expansion in integer powers does not include, and which arises here at one loop.

In terms of potentials, the first two rows of \Cref{tab:classes} have the form of the $\alpha$-attractors \cite{Kallosh:2013yoa,Galante:2014ifa}. These are families of models, originally motivated by supergravity, whose predictions depend on a single parameter $\alpha$ related to the curvature of the field space. Their potentials approach a plateau either exponentially, in the so-called E-models, or as an inverse power of the field, in the polynomial attractors \cite{Kallosh:2022feu}. Comparing the E-model potential with that of a relevant direction gives
\begin{equation}
    V\simeq V_0\left(1-2e^{-\sqrt{2/(3\alpha)}\,\phi}\right),
    \qquad
    \alpha=\frac{4}{\theta^2},
    \label{eq:Emodel}
\end{equation}
so that the Starobinsky model, with $\theta=2$, has $\alpha=1$, and $r\simeq48/(\theta^2N^2)$ is the $\alpha$-attractor result $r\simeq12\alpha/N^2$. In the same way, a marginal direction reproduces the predictions of the polynomial attractors with power $n$. In the $\alpha$-attractors, however, $\alpha$ is a free parameter of the model. Here, it is fixed by the critical exponent of the FP, and the power of the polynomial attractor is fixed by the leading power of the beta function at the plateau. In this sense, what is a free parameter in the attractors becomes here a property of the RG flow, which is determined by the underlying theory and can thus be computed.

\section{Comparison with data}
\label{sec:data}

Each type of running leaves a different imprint on $n_s$ and $r$. Through these observables, the CMB measures the local form of the beta function of $\xi$ at the scale of inflation, and the question is whether current data are precise enough to tell one type from another. The leading-order predictions of \Cref{tab:classes} cannot answer it, since their corrections are comparable to the current uncertainty on $n_s$ \cite{AtacamaCosmologyTelescope:2025blo,Balkenhol:2025wms}. We therefore compute the exact predictions of a set of representative trajectories and compare them with the latest CMB and BAO data.

\subsection{\texorpdfstring{Trajectories and data}{Trajectories and data}}
\label{sec:method}

The procedure is the same for every trajectory. Given $|\xi(t)|$, we compute $\gamma(t)$ and $\gamma'(t)$, find $t_\mathrm{end}$ from $\gamma=\gamma_\mathrm{end}$, solve \labelcref{eq:N_exact} for $t_N$ and evaluate \labelcref{eq:ns_r_exact} there. This requires one root and one integral per trajectory, and no expansion in $\gamma$ is made. We take $N=55$ as the reference value and show the range $N=50$--$60$, and we refer to \Cref{app:tables} for the numbers behind the statements of this section.

We consider two kinds of trajectories. For each type of running that ends inflation, we take as simple representatives the relevant direction \labelcref{eq:relevant} with $\theta=2$ and $3$, the Starobinsky model, the marginal direction \labelcref{eq:AFdriven} with $n=1$ and $c=1$, and the growth $|\xi|\propto t^m$ with $m=1$ and $2$. The models built near an interacting FP in \cite{Bonanno:2015fga,Bonanno:2018gck,Platania:2019qvo} are specified by the critical exponents and by the constants of the linearized flow, and we represent them by the relevant direction with $\theta$ left free. In the RG-improved Lagrangian of \cite{Bonanno:2018gck}, it is $1/|\xi|$, rather than $|\xi|$, that is linear in $e^{-\theta t}$, which for $\theta=2$ gives the Starobinsky form. The two choices share the leading behavior and differ in the subleading terms.

\looseness=-1
In addition, we take the one-loop trajectories of \cite{Liu:2025nwz,Liu:2026plm}, for which $\xi(t)$ is known in closed form along the whole of inflation and given by \labelcref{eq:xi_t,eq:gamma_LA}. The trajectories of \cite{Liu:2025nwz} are built with the momentum-induced running, which, as discussed in \Cref{sec:oneloop}, does not end inflation on the tachyon-free branch. We include them only through their profiles $|\xi(t)|$, which coincide, up to the normalization, with those of the standard running on the tachyon-free branch at the same $\lambda_\mathrm{tH}$, and for which the map gives the published predictions.

\begin{figure*}[t]
    \centering
    \includegraphics[width=0.62\textwidth]{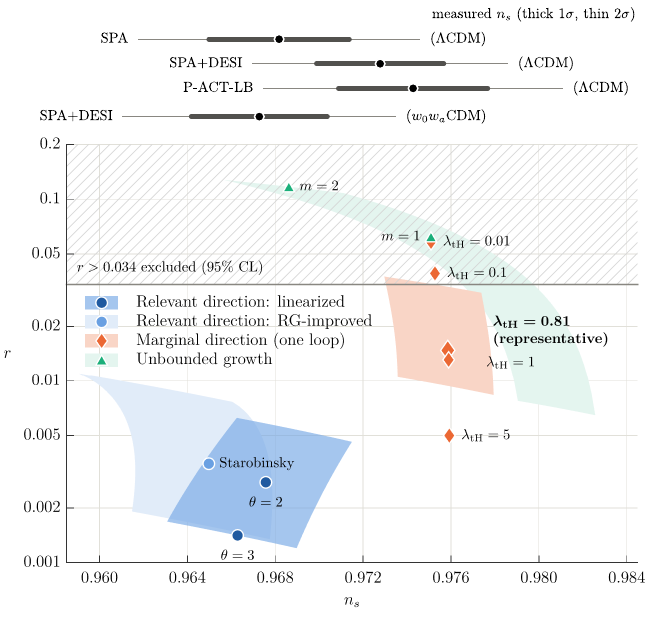}
    \caption{Exact first-order $n_s$ and $r$ for $N=50$--$60$. Each color covers one type of running, i.e., the relevant direction for $\theta=1.3$--$3$, the one-loop trajectories for $0.15\lesssim\lambda_\mathrm{tH}<1.79$ and the growth for $m=0.1$--$2$. For the relevant direction, the darker band has the linearized shape $1-e^{-\theta t}$ and the lighter one the RG-improved shape $1/(1+e^{-\theta t})$, on which the Starobinsky model lies ($\theta=2$). The points mark the trajectories of \Cref{sec:method} at $N=55$, where $\theta=2$ and $3$ have the linearized shape, and the bold label marks the representative trajectory of \cite{Liu:2026plm}. One-loop points outside the range of $\lambda_\mathrm{tH}$ above fall outside the band, and for $\lambda_\mathrm{tH}\to0$ they tend to the growth with $m=1$. The top strip shows the values \labelcref{eq:ns_data} of $n_s$ (thick $1\sigma$, thin $2\sigma$), and the hatched region is excluded by $r<0.034$ \cite{Balkenhol:2025wms}.}
    \label{fig:nsr}
\end{figure*}

For the comparison with data, we use the combination of Planck, the South Pole Telescope and the Atacama Cosmology Telescope (ACT), labeled SPA, the same with DESI BAO \cite{DESI:2025zgx} (SPA+DESI), and the combination of Planck, ACT DR6, lensing and DESI BAO \cite{DESI:2024mwx} that is labeled P-ACT-LB in \cite{AtacamaCosmologyTelescope:2025blo,AtacamaCosmologyTelescope:2025nti}. For the first two, we take the values of \cite{Balkenhol:2025wms}, where BICEP/Keck is added, which sets $r<0.034$ at $95\%$ confidence and barely changes $n_s$. In $\Lambda$CDM, the three combinations give the first three spectral indices, and the last one is the value for SPA+DESI in $w_0w_a$CDM of \cite{Wen:2026xlj},
\begin{align}
     n_s&=0.9682\pm0.0032 &&\text{(SPA)},
    \nonumber\\
     n_s&=0.9728\pm0.0029 &&\text{(SPA+DESI)},
    \nonumber\\
     n_s&=0.9743\pm0.0034 &&\text{(P-ACT-LB)},
    \nonumber\\
     n_s&=0.9673\pm0.0031 &&\text{(SPA+DESI, $w_0w_a$CDM)}.
    \label{eq:ns_data}
\end{align}

\subsection{Results}
\label{sec:results}

\Cref{fig:nsr} shows the exact $n_s$ and $r$ of each trajectory against the data for $N=50$--$60$, and \Cref{tab:results} gives their values at $N=55$ with the distance of $n_s$ from each data combination in units of its uncertainty.

The main feature of the figure is that the trajectories group according to their type of running, as already expected from the leading-order predictions of \Cref{tab:classes}, since there $n_s$ does not depend on $\theta$ or on $c$. The relevant directions with $\theta\geq2$, Starobinsky included, have the lowest $n_s$ and the smallest $r$. The marginal direction lies at a higher $n_s$, with an $r$ several times larger, and the one-loop trajectories fall on top of it, since their running is of this type with $n=1$. The growth with $m=1$ and $2$ gives too large an $r$ and is excluded, and, since $r\simeq4m/N$ at leading order, so is any growth with $m\gtrsim1/2$. A growth with smaller $m$ meets the bound on $r$, but the exact expressions then give $n_s\gtrsim0.978$ at $N=55$, more than $3\sigma$ above SPA alone and at least $1$--$2\sigma$ above the two combinations with DESI.

Within the family of marginal directions, it is the matter content that sets the position along $r$, while $n_s$ hardly moves. For the one-loop trajectories, going from $\lambda_\mathrm{tH}=0.01$ to $5$ lowers $r$ by an order of magnitude and leaves $n_s$ practically unchanged. For small $\lambda_\mathrm{tH}$, the trajectory is still in the growth regime at horizon crossing, while, for large $\lambda_\mathrm{tH}$, it is a marginal direction. The bound on $r$ then requires $\lambda_\mathrm{tH}\gtrsim0.15$, as found in \cite{Liu:2026plm}. In the opposite direction, the one-loop running can only be trusted while the theory remains perturbative. In their study, this is imposed by requiring the loop-expansion parameter $\mathcal{N}\lambda/(16\pi^2)$ to stay below one until the end of inflation, which gives $\lambda_\mathrm{tH}<1.79$. Since $r$ decreases as $\lambda_\mathrm{tH}$ grows, the perturbative one-loop trajectories cannot reach arbitrarily small $r$. At $N=55$, they satisfy
\begin{equation}
    r\geq r_\mathrm{min}=0.0093.
    \label{eq:rmin}
\end{equation}

Since the loop-expansion parameter grows toward the IR, the bound becomes stronger if it is imposed further along the roll. Where the accelerated expansion of the Einstein-frame background ends, slightly after $\epsilon_V=1$, it gives $\lambda_\mathrm{tH}<1.61$ and $r_\mathrm{min}\simeq0.010$, and, at the zero of $\xi$, $r_\mathrm{min}\simeq0.013$ \cite{Liu:2026plm}, so that \labelcref{eq:rmin} is the most conservative of these three values.

Concerning the differences within each group, the type of running fixes only the leading behavior of $|\xi(t)|$ near the plateau, and with it the leading-order results. In the exact computation, however, $t_N$ is obtained from \labelcref{eq:N_exact}, which involves the whole trajectory down to the end of inflation. There, $|\xi|$ is no longer close to $\xi_\infty$, and trajectories of the same type can therefore differ. For instance, the Starobinsky form $1/(1+e^{-2t})$ and the relevant direction $1-e^{-2t}$ have the same $\theta$, but their values of $n_s$ in \Cref{tab:results} differ by almost $1\sigma$ of the current measurements.

The part of the trajectory between the window and the end of inflation also makes the leading-order expressions overestimate $r$. The excess goes from about $15\%$ for the Starobinsky form to more than $40\%$ for the relevant direction $1-e^{-2t}$, for which it grows as $\theta$ decreases.

\begin{table*}[t]
    \centering
    \renewcommand{\arraystretch}{1.25}
    \footnotesize
    \setlength{\tabcolsep}{6pt}
    \begin{tabular}{llccccc}
        \toprule
        \textbf{Running} & $|\xi(t)|\propto$ & $n_s$ & $r$ & \textbf{SPA} & \textbf{SPA+DESI} & \textbf{P-ACT-LB} \\
        \midrule
        Relevant, $\theta=2$ & $1-e^{-2t}$ & $0.9676$ & $0.0028$ & $-0.2\sigma$ & $-1.8\sigma$ & $-2.0\sigma$ \\
        Starobinsky ($\theta=2$) & $1/(1+e^{-2t})$ & $0.9650$ & $0.0035$ & $-1.0\sigma$ & $-2.7\sigma$ & $-2.7\sigma$ \\
        Relevant, $\theta=3$ & $1-e^{-3t}$ & $0.9663$ & $0.0014$ & $-0.6\sigma$ & $-2.2\sigma$ & $-2.4\sigma$ \\
        Marginal, $n=1$, $c=1$ & $1-t^{-1}$ & $0.9759$ & $0.0131$ & $+2.4\sigma$ & $+1.1\sigma$ & $+0.5\sigma$ \\
        Representative trajectory of \cite{Liu:2026plm}, $\lambda_\mathrm{tH}=0.81$ & $t/(1+0.81\,t)$ & $0.9759$ & $0.0148$ & $+2.4\sigma$ & $+1.1\sigma$ & $+0.5\sigma$ \\
        Growth, $m=1$ & $t$ & $0.9751$ & $0.0622$ & $+2.2\sigma$ & $+0.8\sigma$ & $+0.2\sigma$ \\
        Growth, $m=2$ & $t^2$ & $0.9686$ & $0.1172$ & $+0.1\sigma$ & $-1.4\sigma$ & $-1.7\sigma$ \\
        \bottomrule
    \end{tabular}
    \caption{Exact first-order $n_s$ and $r$ at $N=55$ for the trajectories of \Cref{sec:method}, and the distance in $n_s$ alone from each data combination of \labelcref{eq:ns_data} \cite{Balkenhol:2025wms,AtacamaCosmologyTelescope:2025blo}, in units of its $1\sigma$ uncertainty. The two growth trajectories are excluded by $r<0.034$ \cite{Balkenhol:2025wms}.}
    \label{tab:results}
\end{table*}

\subsection{What the data can tell}
\label{sec:discrimination}

The relevant and marginal directions thus occupy separate regions of the $(n_s,r)$ plane. In $n_s$, as the last columns of \Cref{tab:results} show, the two regions are separated by about three times the uncertainty of each measurement in \labelcref{eq:ns_data}. In principle, the precision of current data is therefore enough to tell them apart. In practice, however, the answer depends on the data set and on the cosmological model. Without DESI, the relevant direction agrees with SPA, while the marginal direction lies more than $2\sigma$ above it. With DESI, i.e., for the SPA+DESI and P-ACT-LB combinations, the situation is reversed. The relevant direction then lies about $2$--$3\sigma$ below the measurements and the marginal direction within about $1\sigma$ of them. With the CMB and DESI BAO data of \cite{Wen:2026xlj}, for example, $n_s$ moves from $0.9713\pm0.0030$ in $\Lambda$CDM down to $0.9673\pm0.0031$ in $w_0w_a$CDM, which brings the relevant direction within $1\sigma$ of the measurement and places the marginal direction almost $3\sigma$ above it. These distances refer to $N=55$. Since the number of e-folds depends on reheating \cite{Planck:2018jri}, which we do not model, they carry a further uncertainty. For instance, \Cref{fig:nsr} shows that, for a relevant direction, a change $\Delta N=\pm5$ moves $n_s$ by about $1\sigma$. For the moment, $n_s$ alone thus does not decide between the two.

The tensor-to-scalar ratio can settle the question, since the two types predict different ranges of $r$. The one-loop trajectories are bounded from below by \labelcref{eq:rmin}. A relevant direction has instead the leading-order $r$ of \Cref{tab:classes}, which decreases as $1/\theta^2$ and is at or below the Starobinsky value, $r\simeq0.004$ at $N=55$ for $\theta\geq2$, and below $r_\mathrm{min}$ for $\theta\gtrsim1.3$. With the exact expressions, both thresholds move to smaller values of $\theta$, the second one to $\theta\approx0.9$--$1.3$ depending on the shape. For the shape $1/(1+e^{-\theta t})$, which gives the upper end, $\gamma$ stays below $\theta/2$, so that inflation ends only for $\theta>2\gamma_\mathrm{end}\simeq1.27$. Both ranges lie below the current bound, and separating them requires an uncertainty on $r$ of order $10^{-3}$, the target of upcoming CMB experiments \cite{SimonsObservatory:2018koc,CMB-S4:2020lpa,LiteBIRD:2022cnt}. These thresholds compare the two types at the same $N$, and, close to them, the two ranges overlap once $N$ is left free between $50$ and $60$. For $\theta\geq2$, instead, $r\leq0.0042$ for both shapes and any $N$ in that interval, against $r\geq0.0084$ for the one-loop trajectories (\Cref{tab:N5060,tab:thresholds}), i.e., a separation of about $4\times10^{-3}$ that does not rely on $N$. A measurement of that precision would either detect the tensor modes of the one-loop trajectories or exclude them, as long as the loop expansion holds.

\looseness=-1
A bound on $r$ then becomes a bound on the critical exponent of the FP. Through the dictionary \labelcref{eq:Emodel}, the leading-order bound $\theta\geq2$, i.e., $r\lesssim0.004$, reads $\alpha\leq1$, i.e., $\theta$ is constrained through the parameter that labels the $\alpha$-attractors. The critical exponent is, in turn, what FRG computations determine, so that the two can be compared. In pure gravity, the smallest critical exponent with a positive real part is real and lies at $\theta\approx1.2$--$2.4$, both in $f(R)$ truncations beyond quadratic order \cite{Codello:2008vh,Falls:2014tra} and with the Weyl term included \cite{Benedetti:2009rx,Falls:2020qhj,Sen:2021ffc}. For the matter content of the Standard Model, the gravity-matter FPs used for inflation in \cite{Bonanno:2018gck} have $\theta\approx2$. These values depend on the scheme \cite{Baldazzi:2021orb} and on the truncation, where $R^2$ also mixes with the Gauss-Bonnet term \cite{Knorr:2021slg}, and they are obtained for actions that include the EH term. Taken at face value, they nevertheless place a FP trajectory at or below the lower bound of the one-loop trajectories, i.e., in a range of $r$ that the latter cannot reach within the loop expansion.

In this sense, the tensor-to-scalar ratio is where the two UV behaviors make different predictions, with values above $r_\mathrm{min}$ for the one-loop trajectories and smaller ones for an interacting FP whose critical exponent is above about one, so that a measurement of $r$ with an uncertainty of order $10^{-3}$ would tell them apart for $\theta\gtrsim2$ and, in the second case, turn into a bound on this exponent. Within our map, the tensor modes of the CMB thus become a probe of the UV behavior of quadratic gravity.

\section{Amplitude of the scalar spectrum}
\label{sec:amplitude}

So far, we have only used $n_s$ and $r$, which depend on $\gamma$ and its derivative. They are therefore blind to the overall size of the coupling, since multiplying $\xi$ by a constant does not change $\gamma$. The amplitude of the scalar spectrum is the observable that fixes this size. The next question is thus whether the trajectories that reproduce $n_s$ and $r$ can also reproduce the observed amplitude, and at what price for each UV behavior.

\subsection{The size of the coupling}
\label{sec:size}

Inserting the measured amplitude, $A_s\simeq2.1\times10^{-9}$ \cite{Planck:2018jri}, into \labelcref{eq:LO_NA} and using \labelcref{eq:LO_obs}, we find that the coupling at horizon crossing is fixed whatever the running,
\begin{equation}
    |\xi_N|\simeq128\pi^2A_s\,\gamma_N^2\simeq24\pi^2A_s\,r\simeq5\times10^{-7}\,r.
    \label{eq:xiN}
\end{equation}
For $r\sim10^{-3}$--$10^{-2}$, this gives $|\xi_N|\sim5\times10^{-10}$--$5\times10^{-9}$, which is the usual normalization of $R^2$ inflation. The Starobinsky model \labelcref{eq:xi_Staro} has indeed $|\xi|\to12M_0^2\approx2\times10^{-9}$ at large curvature for the value $M_0\approx1.3\times10^{-5}$ required by the data. The amplitude thus leaves $n_s$ and $r$ untouched and adds one condition on each trajectory, i.e., that $|\xi|$ takes this small value at horizon crossing.

For the one-loop trajectories, this condition is met through the matter content. By \labelcref{eq:xi_t,eq:lambda_t}, the plateau value of $|\xi|$ is
\begin{equation}
    \xi_\infty=\frac{|A|\lambda_0^2}{16\pi^2\lambda_\mathrm{tH}}=\frac{16\pi^2|A|\lambda_\mathrm{tH}}{\mathcal{N}^2},
    \label{eq:xi_plateau}
\end{equation}
so that, at fixed $\lambda_\mathrm{tH}$, the small value \labelcref{eq:xiN} requires a large $\mathcal{N}$. In the range of $\lambda_\mathrm{tH}$ allowed by the bound on $r$ and by the loop expansion, the amplitude then requires, as shown in \cite{Liu:2026plm}, of order $10^6$ to $10^7$ conformal scalars, or $10^5$ to $10^6$ vectors. A complete model along these lines has to accommodate a very large hidden sector, which is the price that the one-loop trajectories pay for the amplitude.

\subsection{Fixed points and the Einstein-Hilbert term}
\label{sec:FP_EH}

For trajectories near an interacting FP, the situation is different. On a relevant direction, $|\xi|$ is close in the window to its FP value, the $\xi_\infty$ of \labelcref{eq:relevant}, and FRG computations give, within truncations, values of order $10^2$. For instance, the FP value of the $R^2$ coupling found in \cite{Benedetti:2009rx} corresponds to $\xi_\infty\approx130$, up to the mixing with the Gauss-Bonnet term. This is ten to eleven orders of magnitude above \labelcref{eq:xiN}. With the pure $R^2/\xi(k)$ action, a FP trajectory can give acceptable values of $n_s$ and $r$ but not the observed amplitude, which the rest of the action has to provide.

The natural place to look is the EH term, which we have left out so far, together with the constant $\kappa$ of the scale identification, which no longer drops out once the EH term is kept. Writing the running Newton coupling as $G_k=g_\mathrm{N}(k)/k^2$, with $g_\mathrm{N}$ dimensionless, the EH term can be written as
\begin{equation}
    \frac{R}{16\pi G_k}=\frac{k^2R}{16\pi g_\mathrm{N}}=\frac{\kappa R^2}{16\pi g_\mathrm{N}},
    \label{eq:EH_R2}
\end{equation}
which is also quadratic in $R$. Added to $R^2/|\xi|$, it turns the coupling into
\begin{equation}
    |\xi_\mathrm{eff}|\coloneqq\frac{R^2}{f}=\left(\frac{1}{|\xi|}+\frac{\kappa}{16\pi g_\mathrm{N}}\right)^{-1}.
    \label{eq:xi_eff}
\end{equation}
All the exact relations of \Cref{sec:setup} hold with $|\xi|\to|\xi_\mathrm{eff}|$, since they are $f(R)$ identities, so $n_s$ and $r$ now follow the running of whichever of the two terms dominates. Near an interacting FP, $g_\mathrm{N}$ and $\xi$ generically approach their FP values with the same critical exponent, the smallest one with a positive real part, so that a relevant direction stays a relevant direction, with $\theta$ this exponent.

The amplitude then requires $|\xi_\mathrm{eff}|\sim10^{-9}$. If, as in \labelcref{eq:action}, the cosmological constant is left out and the EH term dominates \labelcref{eq:xi_eff}, this means
\begin{equation}
    \kappa\simeq\frac{16\pi g_\mathrm{N}}{|\xi_\mathrm{eff}|}\sim5\times10^{10}\,g_\mathrm{N}.
    \label{eq:kappa}
\end{equation}
For $g_\mathrm{N}$ of order one, this places the RG scale at the Planck mass set by $G_k$, far above the Hubble rate, ${k/H=\sqrt{12\kappa}\sim10^6}$, i.e., the hierarchy between the Planck and inflation scales that the amplitude measures. A large proportionality constant between the RG scale and the curvature was already needed in \cite{Bonanno:2018gck}, where the CMB normalization of the $R+R^2$ model built from a FP of the EH truncation fixes it at about $10^5$ for FP couplings of order one. This value is smaller than here because, there, the cosmological constant at the FP adds to $R^2$ a term quadratic in $\kappa$. In this sense, for FP trajectories, the amplitude fixes the constant of the scale identification.

If the matter sector is as large as the one-loop trajectories need, $\theta$ and $\xi_\infty$, which come from FRG computations in pure gravity, no longer apply, since with that much matter the interacting FP is shifted and, depending on the approximation, possibly absent \cite{Dona:2013qba,Meibohm:2015twa}. Meeting the amplitude and the other observables with a single trajectory near an interacting FP thus requires FRG input that includes the matter content.

In summary, the amplitude does not alter the predictions for $n_s$ and $r$, which depend only on the form of the running. It adds one number to each UV behavior, i.e., the size of the hidden sector for the one-loop trajectories and the constant of the scale identification for FP trajectories, and, in both cases, this number is large for the same reason that the scalaron mass of the Starobinsky model is small.

\section{Weyl and Gauss-Bonnet sectors}
\label{sec:discussion}

So far, the Weyl term has entered only through the running of its coupling, and the Gauss-Bonnet term has been left out. Both could, in principle, change $n_s$ and $r$, the former through the perturbations that it carries and the latter through the running of its own coupling. The last question we need to address is thus whether the predictions of \Cref{sec:data} survive when these two sectors are taken into account.

Besides driving $\beta_\xi$ through $\lambda$, the Weyl term carries a massive spin-2 state on the inflationary background, which could modify the spectra if it were light during inflation. Its mass $M_2$ grows with $\lambda$, and, at leading order, it compares to the Hubble rate $H$ as \cite{Liu:2026plm}
\begin{equation}
    \frac{H^2}{M_2^2}\simeq\frac{|\xi|}{24\lambda}.
    \label{eq:M2}
\end{equation}
In the regime $|\xi|\ll\lambda$ of the one-loop trajectories, this state is therefore much heavier than the Hubble rate. For the representative trajectory of \cite{Liu:2026plm}, the ratio \labelcref{eq:M2} is a few times $10^{-6}$ at horizon crossing. In their study, the heavy spin-2 mode was found to rescale the tensor power by $(1+2H^2/M_2^2)^{-1}$, which here differs from one by less than $10^{-5}$. In other words, along these trajectories, the Weyl term enters inflation only through the running of $\lambda$ that drives $\beta_\xi$, and it leaves $n_s$ and $r$ unchanged. For a trajectory near an interacting FP, the ratio \labelcref{eq:M2} is instead set by the values of $|\xi|$ and $\lambda$ at the FP, and the same comparison tells whether this state can be neglected.

The other sector is the Gauss-Bonnet term, i.e., $\sigma$ times the Gauss-Bonnet density added to the Lagrangian of \labelcref{eq:action}. It was left out because it is a total derivative when $\sigma$ is constant or depends only on $k$, which is no longer the case once \labelcref{eq:kR} turns $\sigma$ into a function of the curvature. At one loop, $\sigma$ runs with a constant beta function \cite{Liu:2026plm},
\begin{equation}
    \beta_\sigma\coloneqq\frac{d\sigma}{dt}=\frac{\mathcal{N}_\mathrm{GB}}{16\pi^2},
    \label{eq:beta_sigma}
\end{equation}
where $\mathcal{N}_\mathrm{GB}$ is fixed by the field content. As shown in their study, on a quasi-de Sitter background, the Gauss-Bonnet density equals $R^2/6$ up to terms of second order in slow roll, so that the running part of the term shifts the $R^2$ coupling as
\begin{equation}
    \frac{1}{|\xi|}\to\frac{1}{|\xi|}+\frac{\sigma-\sigma_N}{6},
    \label{eq:xi_GB}
\end{equation}
with $\sigma_N$ the value of $\sigma$ at horizon crossing. Taking the logarithmic derivative as in \labelcref{eq:gamma_def}, the slope at horizon crossing changes by the relative amount
\begin{equation}
    \frac{\delta\gamma_N}{\gamma_N}=-\frac{\beta_\sigma|\xi_N|}{12\gamma_N}\simeq-\frac23\,\mathcal{N}_\mathrm{GB}\,A_s\,\gamma_N,
    \label{eq:dgamma_GB}
\end{equation}
where the last step uses \labelcref{eq:xiN,eq:beta_sigma}. The effect of the Gauss-Bonnet running is thus suppressed by the amplitude of the scalar spectrum.

For the one-loop trajectories, the same effect was estimated in App. H of \cite{Liu:2026plm}, from the Einstein-scalar-Gauss-Bonnet form of the term, as a relative correction $d$ to the slow-roll velocity of the inflaton. Expressed through the map and evaluated at horizon crossing, it reads
\begin{equation}
    d=-\frac23\,\frac{\mathcal{N}_\mathrm{GB}\,A_s\,\gamma_N}{(1-\gamma_N)\left(1-\gamma_N-\frac{\gamma'_N}{2-\gamma_N}\right)}
    \label{eq:dGB}
\end{equation}
for any running, with $\gamma'_N\coloneqq\gamma'(t_N)$. For the solution \labelcref{eq:gamma_LA}, it coincides with their expression, and, at leading order, it reduces to \labelcref{eq:dgamma_GB}. The derivation of both estimates is given in \Cref{app:GB}.

This suppression holds for every trajectory that meets the amplitude. In other words, the running of $\sigma$ would only be felt in the window for
\begin{equation}
    \mathcal{N}_\mathrm{GB}\gtrsim\frac{1}{A_s\gamma_N}\sim10^{10}.
    \label{eq:NGB_min}
\end{equation}
The representative trajectory is far from this regime, since \labelcref{eq:dGB} gives $|d|\sim10^{-5}$, in agreement with the values quoted in that appendix. With the exact expressions, $n_s$ and $r$ accordingly change by less than one part in $10^4$. These are effects on the background. The corresponding shift of the tensor spectrum, estimated in the same appendix, is equally small. Away from the window, however, the Gauss-Bonnet term does matter. It produces the maximum of the effective coupling in the last row of \Cref{tab:classes}, which is behind the de Sitter saddle found in \cite{Liu:2026plm}.

The Gauss-Bonnet running is negligible for any trajectory that meets the amplitude, and, along the one-loop trajectories, the spin-2 state is too heavy to affect the spectra. In the observable window, it is therefore the running of the $R^2$ coupling that determines $n_s$ and $r$.
\section{Conclusions}
\label{sec:conclusions}

In this paper, we have studied which RG trajectories of the couplings of quadratic gravity can inflate and end inflation, and what the CMB can tell about them. Our starting point was the RG improvement of the quadratic action with the RG scale set by the curvature, which turns the running coupling into an $f(R)$ model. Within this approximation, we showed in \Cref{sec:setup} that the first-order slow-roll observables can be written exactly in terms of the logarithmic slope $\gamma$ of the running coupling, with a universal value $\gamma_\mathrm{end}$ at the end of inflation and a closed expression for the number of e-folds. At leading order, the inflaton is the RG time and the potential is the running coupling, and our map reproduces the published one-loop results. In this sense, the cosmological beta function behind the universality classes of inflation becomes, within the RG improvement, the beta function of $\ln|\xi|$.

In \Cref{sec:exit}, we showed that the end of inflation needs $\gamma>0$ and $\gamma'<0$, and that, for a trajectory driven by the Weyl coupling at one loop, both conditions reduce to $\mathrm{sgn}\,\xi=\mathrm{sgn}\,A$. On the tachyon-free branch, which is also the one on which the Einstein frame exists, this means $A<0$. The standard running satisfies it and ends inflation there, while the momentum-induced running in the minimal gauge does not satisfy it and, for $|\xi|\ll\lambda$, does not end inflation on that branch. Since $A$ depends on the definition of the running and, for the momentum-induced one, on the gauge, the way in which the running is defined has a direct consequence for inflation.

In \Cref{sec:window}, we showed that the CMB probes an interval $\Delta t\approx\sqrt r$ of RG time, over which the RG scale changes by about $20\%$. In such a short interval, what the CMB can distinguish is the form of the running, i.e., the way in which the beta function vanishes. Two types of running end inflation within the bound on $r$ over a wide range of their parameters. One is a relevant direction of an interacting FP, for which $|\xi|$ approaches its FP value as a power of the RG scale and the beta function has a simple zero. The other is a marginal direction, for which the approach is logarithmic. They have the form of the exponential and polynomial $\alpha$-attractors, respectively, with $\alpha=4/\theta^2$ fixed by the critical exponent and the power of the polynomial attractor fixed by the order of the zero. A coupling that keeps growing as $|\xi|\propto t^m$ is instead excluded by the bound on $r$ for $m\gtrsim1/2$, while, for smaller $m$, it gives $n_s\gtrsim0.978$ at $N=55$, more than $3\sigma$ above SPA.

In \Cref{sec:data}, we compared the exact predictions of these trajectories with current data. We found that $n_s$ alone does not tell the two types apart, since it favors one or the other depending on the data set, the cosmological model and the number of e-folds. The tensor-to-scalar ratio can do so. For a relevant direction with $\theta\gtrsim0.9$--$1.3$, depending on the shape, $r$ lies, at the same $N$, below the lower bound of the one-loop trajectories, as long as the loop expansion holds until the end of inflation, and, for $\theta\gtrsim2$, the two ranges are about $4\times10^{-3}$ apart for any $N$ between $50$ and $60$, so that they can be separated once $r$ is measured with an uncertainty of order $10^{-3}$. In other words, a bound on $r$ becomes a bound on the critical exponent of the FP, which is a quantity that FRG computations can provide.

In \Cref{sec:amplitude}, we turned to the amplitude of the scalar spectrum, which does not alter the predictions for $n_s$ and $r$ and adds one number to each UV behavior. For the one-loop trajectories, this number is the size of the matter sector, as found in \cite{Liu:2026plm}. For FP trajectories, the FRG values of the $R^2$ coupling are many orders of magnitude too large, so that the amplitude has to come from the rest of the action, and, once the EH term is included, it fixes the constant of the scale identification. Finally, in \Cref{sec:discussion}, we turned to the Weyl and Gauss-Bonnet sectors. Along the one-loop trajectories, the spin-2 state is much heavier than the Hubble rate, and, for every trajectory that meets the amplitude, the effect of the running Gauss-Bonnet coupling is suppressed by the amplitude.

Taken together, these results show the reach of the map. A single function, the logarithmic slope of the running $R^2$ coupling, describes in one formalism the Starobinsky model and the trajectories proposed so far in both UV behaviors of quadratic gravity, and it recovers their published predictions. At the same time, it gives a physical meaning, in terms of the RG flow, to classifications of inflationary models that had been formulated without reference to the running of any coupling. On top of this, it provides a universal condition for inflation to end and a common footing on which all of them can be compared with data. For phenomenology, this means that measuring $n_s$ and $r$ amounts to measuring the local form of the running, so that the CMB becomes a probe of the UV behavior of quadratic gravity.

A gauge-independent determination of the sign of $A$ and FRG values of $\theta$ and of the $R^2$ coupling at the FP in the presence of matter would sharpen these conclusions. We leave for future work the momentum-induced running outside the regime $|\xi|\ll\lambda$ and a description of reheating, which fixes the number of e-folds. In the meantime, the map presented here translates any new result on the running of the $R^2$ coupling into predictions for $n_s$ and $r$.

\begin{acknowledgments}
We thank Benjamin Knorr for reading the manuscript and for his detailed comments. We also thank Ruolin Liu for helpful discussions. CPM thanks Astrid Eichhorn for making possible the research stay at Perimeter Institute in which this project started. This stay was supported by Perimeter Institute and by the Deutsche Forschungsgemeinschaft (DFG, German Research Foundation) under Germany's Excellence Strategy EXC 2181/1 - 390900948 (the Heidelberg STRUCTURES Excellence Cluster). NA is further supported by
the Natural Sciences and Engineering Research Council of Canada (NSERC)
and the Perimeter Institute. Research at Perimeter Institute is supported in part by the Government of Canada through the Department of Innovation, Science and Economic Development Canada and by the Province of Ontario through the Ministry of Colleges and Universities.
\end{acknowledgments}
%

\section*{Appendices}
\crefalias{section}{appsec}
\appendix
\section{Einstein frame and the exact map}
\label{app:derivation}

The expressions of \Cref{sec:map} follow from the Einstein-frame form of an $f(R)$ theory \cite{Sotiriou:2008rp,DeFelice:2010aj,Miranda:2018jhu}, applied to the RG-improved $f(R)$ of \labelcref{eq:S_fR}.

We start from the action \labelcref{eq:S_fR} and introduce an auxiliary field $\chi$ to write it as
\begin{equation}
    S=\int d^4x\sqrt{-g}\,\big[f_\chi(\chi)\,(R-\chi)+f(\chi)\big],
    \label{eq:S_aux}
\end{equation}
with $f_\chi\coloneqq df/d\chi$. The field equation of $\chi$ is
\begin{equation}
    f_{\chi\chi}\,(R-\chi)=0,
    \label{eq:chi_eom}
\end{equation}
so that, for $f_{\chi\chi}\neq0$, one has $\chi=R$ and \labelcref{eq:S_aux} reduces to \labelcref{eq:S_fR}. In this form, the scalar degree of freedom is explicit, although it is still mixed with the metric through the factor $f_\chi$ that multiplies $R$.

The mixing is removed by the conformal transformation
\begin{equation}
    \tilde g_{\mu\nu}=\Omega^2\,g_{\mu\nu},
    \qquad
    \Omega^2\coloneqq2f_\chi,
    \label{eq:conformal}
\end{equation}
which requires $f_\chi>0$. Here, the factor that makes $\Omega^2$ dimensionless is the reduced Planck mass of the Einstein frame, which we set to one. Up to a boundary term, the action then becomes
\begin{equation}
    S=\int d^4x\sqrt{-\tilde g}\left[\frac{\tilde R}{2}-\frac12\,\tilde g^{\mu\nu}\partial_\mu\phi\,\partial_\nu\phi-V(\phi)\right],
    \label{eq:S_E}
\end{equation}
with
\begin{equation}
    \phi\coloneqq\sqrt{\frac32}\,\ln\Omega^2,
    \qquad
    V\coloneqq\frac{U}{\Omega^4},
    \qquad
    U\coloneqq\chi f_\chi-f.
    \label{eq:phi_V}
\end{equation}
This is GR with the canonically normalized scalaron, whose potential is given in parametric form by $V(\chi)$ and $\phi(\chi)$, with $\chi$ equal to the curvature of the Jordan frame. The two frames describe the same solutions as long as $\Omega^2$ is regular and positive.

These expressions hold for any $f(R)$. For the one in \labelcref{eq:S_fR}, \labelcref{eq:dlnf} gives, at $\chi=R$,
\begin{equation}
    f_\chi=\frac{f}{R}\,(2-\gamma)=\frac{R}{|\xi|}\,(2-\gamma).
    \label{eq:f_chi}
\end{equation}
Inserting it in \labelcref{eq:conformal,eq:phi_V}, we find
\begin{equation}
    \Omega^2=\frac{2R}{|\xi|}\,(2-\gamma),
    \qquad
    U=\frac{R^2}{|\xi|}\,(1-\gamma),
    \label{eq:Omega_U}
\end{equation}
and the ratio $U/\Omega^4$ is the potential \labelcref{eq:V_exact}. The conformal factor is positive for $\gamma<2$ and the potential for $\gamma<1$. The curvature drops out of $V$, which depends on it only through $\xi$ and $\gamma$, and this is why the reference scale $R_0$ only enters through the origin of the RG time.

To obtain the slope of the potential, we differentiate $\phi$ and $\ln V$ with respect to $\ln\psi$. With \labelcref{eq:gamma_def}, this gives
\begin{align}
    \frac{d\phi}{d\ln\psi}&=\sqrt{\frac32}\left(1-\gamma-\frac{\gamma'}{2-\gamma}\right),
    \nonumber\\
    \frac{d\ln V}{d\ln\psi}&=\frac{\gamma}{1-\gamma}\left(1-\gamma-\frac{\gamma'}{2-\gamma}\right).
    \label{eq:dphidL}
\end{align}
The two derivatives share the factor in brackets, which carries all the dependence on $\gamma'$. This factor cancels in their ratio, which is the slope $V_{,\phi}/V$ of \labelcref{eq:eps}, and this is why that expression is exact.

The second slow-roll parameter requires one more derivative with respect to $\phi$. Writing it as
\begin{equation}
    \eta_V=\left(\frac{V_{,\phi}}{V}\right)^2+\frac{d}{d\phi}\left(\frac{V_{,\phi}}{V}\right),
    \label{eq:eta_def}
\end{equation}
and using \labelcref{eq:eps} and the first relation of \labelcref{eq:dphidL}, we find
\begin{equation}
    \eta_V=\frac23\left[\frac{\gamma^2}{(1-\gamma)^2}+\frac{\gamma'}{(1-\gamma)^2\left(1-\gamma-\frac{\gamma'}{2-\gamma}\right)}\right].
    \label{eq:eta}
\end{equation}
Inserting \labelcref{eq:eps,eq:eta} in \labelcref{eq:sr_first} then gives \labelcref{eq:ns_r_exact}.

The number of e-folds between horizon crossing and the end of inflation is
\begin{equation}
    N=\int d\phi\,\frac{V}{V_{,\phi}}.
    \label{eq:N_def}
\end{equation}
With \labelcref{eq:eps,eq:dphidL}, its integrand becomes
\begin{equation}
    \frac{dN}{d\ln\psi}=\frac32\,\frac{(1-\gamma)^2}{\gamma}-\frac32\,\frac{(1-\gamma)\,\gamma'}{\gamma\,(2-\gamma)}.
    \label{eq:dNdL}
\end{equation}
The second term is a total derivative, since
\begin{equation}
    \frac{(1-\gamma)\,\gamma'}{\gamma\,(2-\gamma)}=\frac12\,\frac{d\ln[\gamma\,(2-\gamma)]}{d\ln\psi}.
    \label{eq:total_der}
\end{equation}
Integrating \labelcref{eq:dNdL} from $t_\mathrm{end}$ to $t_N$ with the last relation of \labelcref{eq:psi}, we arrive at \labelcref{eq:N_exact}. In turn, the amplitude \labelcref{eq:As_exact} follows from inserting \labelcref{eq:V_exact,eq:eps} in its first equality.

The leading order \labelcref{eq:LO} is obtained by expanding these expressions for small $\gamma$ and $\gamma'$. It can also be written in terms of the beta function \labelcref{eq:beta_abs}. If, along the trajectory, $\beta$ can be written as a function of $|\xi|$, \labelcref{eq:LO} becomes
\begin{align}
    n_s-1&\simeq\frac{\beta}{3|\xi|}\,\frac{d\beta}{d|\xi|}-\frac{\beta^2}{2|\xi|^2},
    &
    r&\simeq\frac{4\beta^2}{3|\xi|^2},
    \nonumber\\
    N&\simeq{6\int_{|\xi_\mathrm{end}|}^{|\xi_N|}}\frac{|\xi|\,d|\xi|}{\beta^2},
    &
    A_s&\simeq\frac{|\xi|^3}{32\pi^2\beta^2},
    \label{eq:beta_functional}
\end{align}
which are the expressions behind the leading-order columns of \Cref{tab:classes}.

\section{Running of the Gauss-Bonnet coupling}
\label{app:GB}

The two estimates of \Cref{sec:discussion} for the running of the Gauss-Bonnet coupling, \labelcref{eq:dgamma_GB,eq:dGB}, are obtained as follows. We denote the Gauss-Bonnet density by
\begin{equation}
    \mathcal{G}\coloneqq R^2-4R_{\mu\nu}R^{\mu\nu}+R_{\mu\nu\rho\sigma}R^{\mu\nu\rho\sigma}.
    \label{eq:G_def}
\end{equation}
On a flat FLRW background, the curvature is
\begin{equation}
    R=6\,(2H^2+\dot H),
    \label{eq:R_FLRW}
\end{equation}
where, in this appendix, the dot on $H$ and $\phi$ denotes the derivative with respect to cosmic time. The Gauss-Bonnet density then takes the form
\begin{equation}
    \mathcal{G}=24H^2\,(H^2+\dot H)=\frac{R^2}{6}-6\dot H^2.
    \label{eq:G_FLRW}
\end{equation}
On the tachyon-free branch, the Lagrangian of \labelcref{eq:action} is $R^2/|\xi|$ on this background. With the Gauss-Bonnet term added, it becomes
\begin{equation}
    \frac{R^2}{|\xi|}+\sigma\mathcal{G}=\left(\frac{1}{|\xi|}+\frac{\sigma-\sigma_N}{6}\right)R^2+\sigma_N\mathcal{G}-6\,(\sigma-\sigma_N)\,\dot H^2.
    \label{eq:L_GB}
\end{equation}
The term $\sigma_N\mathcal{G}$ has a constant coefficient and is a total derivative. The last term vanishes at horizon crossing, and, away from it, it is suppressed with respect to the first one by $\dot H^2/H^4$, which is of second order in slow roll. What remains is an $f(R)$ Lagrangian with the coupling
\begin{equation}
    \frac{1}{|\xi_\mathrm{GB}|}\coloneqq\frac{1}{|\xi|}+\frac{\sigma-\sigma_N}{6},
    \label{eq:xiGB_def}
\end{equation}
which is the shift \labelcref{eq:xi_GB}. Since the relations of \Cref{sec:map} hold for any $f(R)$, the slope that enters the observables is now that of $|\xi_\mathrm{GB}|$. Differentiating \labelcref{eq:xiGB_def} with respect to $t$, and using \labelcref{eq:gamma_def,eq:beta_sigma}, we find
\begin{equation}
    \gamma_\mathrm{GB}\coloneqq\frac12\,\frac{d\ln|\xi_\mathrm{GB}|}{dt}=|\xi_\mathrm{GB}|\left(\frac{\gamma}{|\xi|}-\frac{\beta_\sigma}{12}\right).
    \label{eq:gamma_GB}
\end{equation}
At horizon crossing, where $|\xi_\mathrm{GB}|=|\xi_N|$, this reduces to
\begin{equation}
    \gamma_\mathrm{GB}=\gamma_N-\frac{\beta_\sigma|\xi_N|}{12},
    \label{eq:gammaGB_N}
\end{equation}
which is the first equality of \labelcref{eq:dgamma_GB}. The second one follows from the leading-order amplitude \labelcref{eq:xiN}.

The estimate of \cite{Liu:2026plm} is made instead in the Einstein frame, where only the coupling of the scalaron to the Gauss-Bonnet density is kept, i.e., the term $\sigma(\phi)\,\mathcal{G}$ is added to the Lagrangian of \labelcref{eq:S_E}. In slow roll, the equation of motion of the scalaron is then
\begin{equation}
    3H\dot\phi\simeq-V_{,\phi}+24\,\sigma_{,\phi}H^4,
    \label{eq:KG_GB}
\end{equation}
with all the quantities in the Einstein frame. Using $H^2\simeq V/3$, the velocity of the field per e-fold becomes
\begin{align}
    \frac{d\phi}{d\ln a}&\simeq-\frac{V_{,\phi}}{V}\,(1+d),
    \nonumber\\
    d&\coloneqq-\frac83\,\frac{\sigma_{,\phi}V^2}{V_{,\phi}}.
    \label{eq:d_def}
\end{align}
The three factors of $d$ can be written with the map. The slope $V_{,\phi}/V$ is given in \labelcref{eq:eps}. The other two follow from the first relation of \labelcref{eq:dphidL}, with the last relation of \labelcref{eq:psi}, and from the first equality of \labelcref{eq:As_exact}, respectively, and read
\begin{align}
    \sigma_{,\phi}&=\frac{\beta_\sigma}{\sqrt6\left(1-\gamma-\frac{\gamma'}{2-\gamma}\right)},
    \nonumber\\
    V&=\frac{8\pi^2A_s\,\gamma^2}{(1-\gamma)^2}.
    \label{eq:sigma_phi}
\end{align}
Inserting these expressions and \labelcref{eq:beta_sigma} in \labelcref{eq:d_def}, and evaluating the result at horizon crossing, we obtain \labelcref{eq:dGB}. For small $\gamma_N$ and $\gamma'_N$, it reduces to the second form of \labelcref{eq:dgamma_GB}, so that the two estimates agree at leading order.

\onecolumngrid
\section{Supporting tables}
\label{app:tables}

The tables of this appendix give the numbers behind the statements of \Cref{sec:data}, computed with the exact expressions of \Cref{sec:map} and, where indicated, at leading order. \Cref{tab:numbers} compares the exact $n_s$ and $r$ of \Cref{tab:results} with the leading order of \Cref{tab:classes}.
\begin{table}[H]
    \centering
    \renewcommand{\arraystretch}{1.25}
    \footnotesize
    \setlength{\tabcolsep}{2pt}
    \begin{tabular}{lccccc}
        \toprule
        \textbf{Running} & $|\xi(t)|\propto$ & $n_s$ & $n_s^\mathrm{LO}$ & $r$ & $r^\mathrm{LO}$ \\
        \midrule
        Relevant, $\theta=2$ & $1-e^{-2t}$ & $0.9676$ & $0.9636$ & $0.0028$ & $0.0040$ \\
        Starobinsky ($\theta=2$) & $1/(1+e^{-2t})$ & $0.9650$ & $0.9636$ & $0.0035$ & $0.0040$ \\
        Relevant, $\theta=3$ & $1-e^{-3t}$ & $0.9663$ & $0.9636$ & $0.0014$ & $0.0018$ \\
        Marginal, $n=1$ & $1-t^{-1}$ & $0.9759$ & $0.9758$ & $0.0131$ & $0.0161$ \\
        Growth, $m=1$ & $t$ & $0.9751$ & $0.9727$ & $0.0622$ & $0.0727$ \\
        Growth, $m=2$ & $t^2$ & $0.9686$ & $0.9636$ & $0.1172$ & $0.1455$ \\
        \bottomrule
    \end{tabular}
    \caption{Exact first-order slow roll against the leading order (LO) of \Cref{tab:classes} at $N=55$. The marginal direction has $c=1$, a choice that, at leading order, only affects $r$.}
    \label{tab:numbers}
\end{table}

\filbreak
\Cref{tab:N5060} gives the exact $n_s$ and $r$ of every trajectory for $N=50$--$60$ and the RG time covered at $N=55$ by the CMB window, from $N=55$ to $48$, and by the whole of inflation. For the marginal direction $1-c/t$, $r$ goes from $0.0064$ to $0.024$ as $c$ goes from $0.3$ to $3$.
\begin{table}[H]
    \centering
    \renewcommand{\arraystretch}{1.15}
    \footnotesize
    \begin{tabular}{lcccccccc}
        \toprule
        & \multicolumn{2}{c}{$N=50$} & \multicolumn{2}{c}{$N=55$} & \multicolumn{2}{c}{$N=60$} & \multicolumn{2}{c}{$\Delta t$ \textbf{at} $N=55$} \\
        \cmidrule(lr){2-3}\cmidrule(lr){4-5}\cmidrule(lr){6-7}\cmidrule(lr){8-9}
        \textbf{Running} & $n_s$ & $r$ & $n_s$ & $r$ & $n_s$ & $r$ & \textbf{window} & \textbf{inflation} \\
        \midrule
        Relevant, $\theta=2$ & $0.9645$ & $0.0033$ & $0.9676$ & $0.0028$ & $0.9701$ & $0.0024$ & $0.057$ & $1.44$ \\
        Starobinsky ($\theta=2$) & $0.9616$ & $0.0042$ & $0.9650$ & $0.0035$ & $0.9678$ & $0.0030$ & $0.065$ & $2.11$ \\
        Relevant, $\theta=3$ & $0.9631$ & $0.0017$ & $0.9663$ & $0.0014$ & $0.9690$ & $0.0012$ & $0.041$ & $1.11$ \\
        Marginal, $n=1$ & $0.9735$ & $0.0147$ & $0.9759$ & $0.0131$ & $0.9779$ & $0.0118$ & $0.126$ & $2.27$ \\
        Growth, $m=1$ & $0.9727$ & $0.0680$ & $0.9751$ & $0.0622$ & $0.9771$ & $0.0573$ & $0.287$ & $4.34$ \\
        Growth, $m=2$ & $0.9657$ & $0.1279$ & $0.9686$ & $0.1172$ & $0.9711$ & $0.1081$ & $0.409$ & $6.17$ \\
        \midrule
        One-loop, $\lambda_\mathrm{tH}=0.01$ & $0.9727$ & $0.0639$ & $0.9751$ & $0.0583$ & $0.9771$ & $0.0536$ & $0.278$ & $4.25$ \\
        One-loop, $\lambda_\mathrm{tH}=0.1$ & $0.9729$ & $0.0434$ & $0.9753$ & $0.0391$ & $0.9773$ & $0.0356$ & $0.224$ & $3.67$ \\
        One-loop, $\lambda_\mathrm{tH}=1$ & $0.9735$ & $0.0147$ & $0.9759$ & $0.0131$ & $0.9779$ & $0.0118$ & $0.126$ & $2.27$ \\
        One-loop, $\lambda_\mathrm{tH}=5$ & $0.9735$ & $0.0056$ & $0.9759$ & $0.0050$ & $0.9779$ & $0.0045$ & $0.076$ & $1.43$ \\
        \cite{Liu:2026plm}, representative & $0.9735$ & $0.0166$ & $0.9759$ & $0.0148$ & $0.9778$ & $0.0133$ & $0.134$ & $2.40$ \\
        \bottomrule
    \end{tabular}
    \caption{Exact first-order slow roll for $N=50$--$60$, and RG time covered by the CMB window and by the whole of inflation. The marginal direction has $c=1$. The one-loop rows use the profiles $|\xi(t)|$ of \cite{Liu:2025nwz}, as explained in \Cref{sec:method}. Those with $\lambda_\mathrm{tH}=0.01$, $0.1$ and $5$ lie outside the range $0.15\lesssim\lambda_\mathrm{tH}<1.79$ that the bound on $r$ and the loop expansion allow in \Cref{sec:results}, and only show the trend. For $\lambda_\mathrm{tH}=1$, the numbers coincide with those of the marginal direction, since, by \labelcref{eq:xi_t}, that trajectory is the marginal direction with $n=1$ and $c=1/\lambda_\mathrm{tH}=1$, up to a shift of $t$.}
    \label{tab:N5060}
\end{table}

\filbreak
\Cref{tab:thresholds} gives the $\theta$ at which $r$ crosses $0.004$, the leading-order Starobinsky value at $N=55$, and the one at which it reaches the lower bound \labelcref{eq:rmin}.
\begin{table}[H]
    \centering
    \renewcommand{\arraystretch}{1.15}
    \footnotesize
    \setlength{\tabcolsep}{3pt}
    \begin{tabular}{lcccccc}
        \toprule
        & \multicolumn{3}{c}{$r<0.004$ \textbf{for} $\theta>$} & \multicolumn{3}{c}{$r=r_\mathrm{min}$ \textbf{at} $\theta=$} \\
        \cmidrule(lr){2-4}\cmidrule(lr){5-7}
        & $N=50$ & $55$ & $60$ & $N=50$ & $55$ & $60$ \\
        \midrule
        Leading order & $2.19$ & $1.99$ & $1.83$ & $1.35$ & $1.31$ & $1.27$ \\
        $1-e^{-\theta t}$ & $1.76$ & $1.58$ & $1.43$ & $0.88$ & $0.86$ & $0.85$ \\
        $1/(1+e^{-\theta t})$ & $2.05$ & $1.87$ & $1.73$ & $1.32$ & $1.29$ & $1.27$ \\
        \bottomrule
    \end{tabular}
    \caption{Thresholds in $\theta$ for a relevant direction, where $0.004$ is the leading-order value of $r$ for Starobinsky at $N=55$. For $N=50$ and $60$, we scale $r_\mathrm{min}=0.0093$ as $N^{-4/3}$, which agrees with the values $0.0105$ and $0.0084$ of \cite{Liu:2026plm} to within $2\%$.}
    \label{tab:thresholds}
\end{table}

\filbreak
\Cref{tab:rtheta} compares the leading-order $r$ of a relevant direction with the exact one for two shapes of $|\xi(t)|$.
\begin{table}[H]
    \centering
    \renewcommand{\arraystretch}{1.15}
    \footnotesize
    \begin{tabular}{cccccccccc}
        \toprule
        & \multicolumn{3}{c}{\textbf{Leading order}} & \multicolumn{3}{c}{$|\xi|\propto1-e^{-\theta t}$} & \multicolumn{3}{c}{$|\xi|\propto1/(1+e^{-\theta t})$} \\
        \cmidrule(lr){2-4}\cmidrule(lr){5-7}\cmidrule(lr){8-10}
        $\theta$ & $N=50$ & $55$ & $60$ & $N=50$ & $55$ & $60$ & $N=50$ & $55$ & $60$ \\
        \midrule
        $1.3$ & $0.0114$ & $0.0094$ & $0.0079$ & $0.0063$ & $0.0053$ & $0.0046$ & $0.0110$ & $0.0091$ & $0.0077$ \\
        $1.4$ & $0.0098$ & $0.0081$ & $0.0068$ & $0.0056$ & $0.0048$ & $0.0041$ & $0.0090$ & $0.0075$ & $0.0063$ \\
        $1.5$ & $0.0085$ & $0.0071$ & $0.0059$ & $0.0051$ & $0.0043$ & $0.0037$ & $0.0077$ & $0.0064$ & $0.0054$ \\
        $1.7$ & $0.0066$ & $0.0055$ & $0.0046$ & $0.0042$ & $0.0036$ & $0.0031$ & $0.0058$ & $0.0049$ & $0.0041$ \\
        $2$ & $0.0048$ & $0.0040$ & $0.0033$ & $0.0033$ & $0.0028$ & $0.0024$ & $0.0042$ & $0.0035$ & $0.0030$ \\
        $2.5$ & $0.0031$ & $0.0025$ & $0.0021$ & $0.0023$ & $0.0019$ & $0.0016$ & $0.0027$ & $0.0023$ & $0.0019$ \\
        $3$ & $0.0021$ & $0.0018$ & $0.0015$ & $0.0017$ & $0.0014$ & $0.0012$ & $0.0019$ & $0.0016$ & $0.0013$ \\
        \bottomrule
    \end{tabular}
    \caption{$r$ for a relevant direction, leading order against the exact expressions for two shapes of $|\xi(t)|$.}
    \label{tab:rtheta}
\end{table}

\twocolumngrid

\clearpage
\bibliography{references}

\end{document}